\documentclass[aps,prd,amsmath,amssymb,superscriptaddress,nofootinbib,floatfix,10pt]{revtex4-2}

\usepackage{graphicx}
\usepackage{dcolumn}
\usepackage{bm}
\usepackage{hyperref}

\begin{document}
\title{Coupled geometric quantum gravito-electromagnetic fluctuations in preinflation}
\author{Alan Sebasti\'an Morales}
\email{alanmorales@mdp.edu.ar}
\affiliation{Instituto de Investigaciones F\'{\i}sicas de Mar del Plata (IFIMAR), Consejo Nacional de Investigaciones Cient\'{\i}ficas y T\'ecnicas (CONICET), Mar del Plata, Argentina}
\author{Juan Ignacio Musmarra}
\email{jmusmarra@mdp.edu.ar}
\affiliation{Instituto de Investigaciones F\'{\i}sicas de Mar del Plata (IFIMAR), Consejo Nacional de Investigaciones Cient\'{\i}ficas y T\'ecnicas (CONICET), Mar del Plata, Argentina}
\affiliation{Departamento de F\'{\i}sica, Facultad de Ciencias Exactas y Naturales, Universidad Nacional de Mar del Plata, Funes 3350, C.P. 7600, Mar del Plata, Argentina}
\author{Mauricio Bellini}
\email{mbellini@mdp.edu.ar}
\affiliation{Instituto de Investigaciones F\'{\i}sicas de Mar del Plata (IFIMAR), Consejo Nacional de Investigaciones Cient\'{\i}ficas y T\'ecnicas (CONICET), Mar del Plata, Argentina}
\affiliation{Departamento de F\'{\i}sica, Facultad de Ciencias Exactas y Naturales, Universidad Nacional de Mar del Plata, Funes 3350, C.P. 7600, Mar del Plata, Argentina}

\begin{abstract}
We study coupled gravito-electromagnetic geometric fluctuations during preinflation within a geometric phase transition framework. Starting from an extended Einstein--Hilbert action with boundary terms on a torsion-free manifold with non-metricity, the metric fluctuation trace $\hat\sigma=\bar g^{\alpha\beta}\delta\hat\Psi_{\alpha\beta}$ couples to the electromagnetic potential via $\hat\Omega^\mu=\hat\sigma^\mu+a\,\hat A^\mu$. Enforcing Hermiticity on the coincident electromagnetic correlators ($C_{\mu\nu}^*=C_{\nu\mu}$) sets $A_{12}=0$, ensuring $\langle\hat F_{12}\rangle=0$ and an identically vanishing $012$ component of $d\langle\hat F\rangle$, while leaving orthogonal azimuthal electric and polar magnetic mean fields sourced by the non-integrable quantum derivative $\hat\partial_\mu$. At linear order, the scalar trace $\delta\hat\sigma$ and transverse-traceless tensor modes $\hat h^{TT}_{\alpha\beta}$ (with the Lichnerowicz curvature coupling) propagate with geometric friction coefficients $\gamma_\sigma=\gamma[3-\bar\theta(\zeta)]$ and $\gamma_h=\gamma[2-\bar\theta(\zeta)]$. In the branch $\zeta>\zeta_c\simeq 5.759$ ($\eta<0$), $\lambda_0$, $\langle\hat\phi\hat\phi\rangle$, $\xi^2$, and $p_h=\sqrt{A_t}\gamma_h$ are simultaneously positive. For a future-directed comoving observer ($u^0=-CX$), a massless inflaton with friction $p_\varphi$ yields a red tilt $n_s-1=-p_\varphi$, matching Planck for $p_\varphi\simeq 0.0351$. Both scalar and tensor modes freeze on superhorizon scales, giving $\bar r(K)\propto K^{p_\varphi-p_h}$ (suppressed on small scales for $p_h>p_\varphi$), and exact Hankel bounds at horizon crossing. Finally, a second-order $\delta N$ calculation for the quadratic preinflationary potential $V(\varphi)=\frac{1}{2}m^2\varphi^2$ yields an explicit local curvature bispectrum with $f_{\rm NL}^{\rm local}=-\frac{5}{6}A_t m^2/(3+p_\varphi)$, naturally small, negative, and compatible with Planck.
\end{abstract}
\maketitle

\section{Introduction and motivation}

Standard inflationary models have proven remarkably successful in resolving the horizon, flatness, and magnetic monopole problems \cite{liddle,baumann,kolb90,linde05}, while simultaneously providing a robust mechanism for generating the primordial density perturbations that seed cosmic structure \cite{mfb,mukhanov05,mc81,hawk82,guthpi,bst}. However, the classical description of the early universe typically breaks down as one approaches the initial singularity, where curvature invariants diverge and quantum gravitational effects become non-negligible \cite{rovelli04,thiemann07,bojowald08,aps06}. A complete cosmological paradigm requires understanding the \emph{preinflationary epoch}---a primordial stage prior to the standard accelerated expansion, during which the geometry of spacetime itself undergoes fundamental quantum and topological transitions. Rather than assuming a smooth, already-inflating manifold, addressing this ultra-high energy regime demands a rigorous formulation of how classical geometric continuity, causal structure, and local symmetries emerge from an underlying quantum state of spacetime.

A central challenge in preinflationary physics is modeling how a smooth, causally connected hyperbolic spacetime emerges from a quantum geometric state. In this framework, boundary variations and extended geometric flows play a critical role, modifying the effective Einstein field equations through nonperturbative vacuum contributions. Rather than treating the background spacetime as a rigid classical canvas, a consistent description must account for the intrinsic coupling between quantum gravitational fluctuations, background scalar fields driving the dynamics, and gauge fields present during the topological phase transition. In particular, the dynamical interplay between the geometry of the boundary and the interior field equations suggests that boundary terms are not merely surface artifacts to be eliminated \cite{york72,gh77,gibbons78}, but may generate nontrivial field dynamics that influence the global topology of the early universe.

In standard semiclassical cosmology, gravity is typically treated as a classical geometric background upon which quantum matter fields evolve. However, at the preinflationary scale, quantum geometric fluctuations dynamically perturb the underlying spacetime metric, rendering the classical Levi-Civita connection insufficient to describe the full quantum transport \cite{pal, olmo, capozziello, wald, mtw}. To properly incorporate these quantum gravito-electromagnetic fluctuations, one must go beyond the standard Riemannian geometry by introducing an extended manifold where connection variations reflect nonlocal quantum displacements. Within this framework, the boundary variations of the action give rise to a relativistic Ricci flow \cite{hamilton82,perelman02,chowknopf,ri}, effectively replacing the cosmological constant with a dynamic, scale-dependent quantum parameter $\lambda(x^\mu)$. This mechanism offers a possible setting for a topological phase transition---shifting the spacetime signature from an early Euclidean-like state to an expanding hyperbolic manifold---and generates nonlinear couplings between the preinflationary inflaton field $\hat{\varphi}$, the background geometry, and vacuum electromagnetic gauge fields.

Furthermore, the existence of such gravito-electromagnetic couplings in the preinflationary regime motivates the question of the origin of primordial magnetic fields \cite{tw88,ratra92,subramanian16,durrer13} and non-Gaussianities in the cosmic microwave background (CMB) \cite{maldacena, bartolo, komatsu01, cz04, seery05, chen07}. When vacuum vector gauge fields are dynamically coupled to the preinflationary inflaton field $\hat{\varphi}$ through quantum geometric boundary flows, the conformal invariance of the electromagnetic action is broken without the need for ad hoc coupling functions. Establishing a self-consistent geometrical framework for this preinflationary phase transition is therefore essential for connecting quantum gravity models with precision cosmological observations.

Several aspects of relativistic quantum geometry (RQG) in gravito-electromagnetism and early-universe cosmology have been investigated in earlier works. In particular, Ref.~\cite{rrb19} formulated a classical geometrization of gravito-electromagnetic interactions and nonperturbative gravitational waves from boundary terms on a torsion-free manifold with non-metricity (retaining the classical integrable field strength $F=dA$ without specifying a preinflationary cosmological background or quantizing fluctuations), while Ref.~\cite{br22} studied boundary-induced electromagnetic fluctuations in early-universe settings. The quantum-geometric dynamics of preinflation and the suppression of primordial gravitational-wave amplitudes were subsequently analyzed in Refs.~\cite{bellini23a,bellini23b}, and a coupled gravito-electromagnetic flow equation was formulated in Ref.~\cite{apj24}. The present work extends those analyses in three specific directions: (i) we formulate the coupled system directly on the dressed metric $\bar{g}_{\alpha\beta}(\zeta)$ with nonvanishing $\eta$ and $b=\zeta\eta$, solving the electromagnetic two-point correlators under explicit Hermiticity ($C_{\mu\nu}^*=C_{\nu\mu}$) to isolate the surviving orthogonal electric and magnetic mean fields; (ii) we derive the linearized dynamics of the scalar trace $\delta\hat{\sigma}$, the inflaton $\hat{\varphi}$, and the transverse-traceless tensor modes $\hat{h}^{TT}_{\alpha\beta}$ (incorporating the Lichnerowicz curvature coupling) with their exact $\bar{\theta}(\zeta)$-dependent geometric friction coefficients; and (iii) we identify the physically consistent parameter branch $\zeta>\zeta_c\simeq 5.759$ in which geometric friction simultaneously generates a red scalar spectral tilt consistent with Planck and a scale-dependent suppression of the tensor-to-scalar ratio $\bar{r}(K)$, evaluated via exact Hankel functions at horizon crossing.

The paper is organized as follows. Section~\ref{sec:EH} introduces the extended action, the decomposition of the metric fluctuation, the modified field equations, and the Hermitian electromagnetic sector. Section~\ref{sec:masses} derives the linearized dynamics and effective geometric friction of the scalar trace $\delta\hat\sigma$ and the inflaton field $\hat\varphi$. Section~\ref{sec:tensor} derives the linearized dynamics of the transverse-traceless modes $\hat h^{TT}_{\alpha\beta}$, the resulting scale-dependent tensor-to-scalar ratio $\bar r(K)$, the exact horizon-crossing bounds, and a brief dimensional consistency remark on local non-Gaussianity. Section~\ref{sec:conc} presents our final remarks and conclusions.

\section{The Einstein--Hilbert action and basic mathematical concepts}\label{sec:EH}

To construct a self-contained description of coupled gravito-electromagnetic fluctuations during preinflation, we first establish the background topological phase transition, the extended Palatini manifold with non-metricity, the dressed metric $\bar{g}_{\alpha\beta}(\zeta)$, and the Hermitian two-point correlators of the electromagnetic sector.

The emergence of a hyperbolic spacetime in the baby universe ($i,j=1,2,3$),
\begin{equation}
dS^2 = d\tau^2 + g_{ij}\,dx^i\,dx^j,
\end{equation}
can be modeled via a complex time parametrization $\tau(t)=c\int e^{i\chi(t)}dt$ \cite{hh83,vilenkin88}, where $c$ is the speed of light. In this work, we employ spherical coordinates $(r,\vartheta,\phi)$ to describe space. Furthermore, the phase $\chi(t) \in (0, \pi/2]$ characterizes the dynamical topological transition from a Euclidean manifold to a hyperbolic spacetime. This transition parameter is intrinsically linked to the expansion rate through the Hubble rate $H_0$ of the preinflationary background,
\begin{equation}
\chi(t) = \frac{\pi}{2} e^{-H_0 t},
\end{equation}
where $t$ denotes cosmic time. Beginning at $\chi(t=0)\equiv \chi_0 = \pi/2$, the phase decreases monotonically and asymptotically toward $0$. As a result, $\tau(t)$ defines a complex trajectory evolving from purely imaginary at early times to asymptotically real at late times \cite{mb1}. This mechanism underlies the preinflationary phase transition \cite{pr,pre,prei,prei1,prei2,prei3}, describing the creation of a causally connected spacetime bubble that triggers an epoch of accelerated cosmic inflation \cite{in0,in1,in11,in2,in3,in33,in333,hm,in4,b1,vega1,vega2,vega3,vega4,mrv} governed by a near-vacuum equation of state, which eventually decays, giving rise to particle production \cite{kls94}.

To develop a nonperturbative theory, we must include these boundary terms in the action---which serves as the measure of the physical theory---and require that it be preserved. Because relativistic spacetime describes a finite region of causally connected events that evolves dynamically under quantum fluctuations, it must be treated as an open system altered by its environment. These environmental fluctuations are accounted for through the boundary terms of the varied action. Although the action is treated from a quantum perspective, its integrand must be constructed from integrable (classical) physical and geometric quantities. Consequently, we incorporate the contribution of the Lagrangian---built from quantum fields---via its expectation value on the background Riemannian manifold. To account for these quantum dynamics in the early universe, we start from the Einstein--Hilbert (EH) action:
\begin{equation}\label{action}
\mathcal{I} = \int d^4x \sqrt{-g} \left\{ \frac{R}{2\kappa} + \langle B | \hat{\mathcal{L}}_{m} | B \rangle \right\},
\end{equation}
where $\langle B | \hat{\mathcal{L}}_{m} | B \rangle$ evaluates the background expectation value of the field Lagrangian on the Riemannian manifold. The physical state $|B\rangle$ is defined in the Heisenberg picture. Here, $R = g^{\alpha\beta}R_{\alpha\beta}$ is the Ricci scalar, $g_{\alpha\beta}$ is the metric tensor with determinant $g$ and signature $(+,-,-,-)$, and $\kappa = 8\pi G / c^4$. Metric compatibility ($\nabla_\mu g_{\alpha\beta} = 0$)\footnote{Throughout this work, $\nabla_{\beta}\hat{\Omega}^{\alpha}$ denotes the covariant derivative of a vector field $\hat{\Omega}^{\alpha}$ on the Riemannian manifold generated by $g_{\alpha\beta}$, and ${\Box}\equiv g^{\alpha\beta} \nabla_{\alpha}\nabla_{\beta}$ is the corresponding d'Alembert operator.} ensures that the connection coincides with the Levi-Civita connection \cite{carroll},
\begin{equation}
{\Gamma}^{\alpha}_{\beta\nu} = \frac{1}{2} g^{\alpha\mu} \left( g_{\mu\beta,\nu} + g_{\nu\mu,\beta} - g_{\beta\nu,\mu} \right),
\end{equation}
which is symmetric in its lower indices.

Varying the background action \eqref{action} yields the equation of motion:
\begin{equation}\label{delta0}
\delta \mathcal{I} = \int d^4x \sqrt{-g} \left[ \delta g^{\alpha\beta} G_{\alpha\beta} + \kappa \,{\delta g}^{\alpha\beta}\langle B |  \hat{T}_{\alpha\beta} | B \rangle + \langle B | g^{\alpha\beta} \delta\hat{R}_{\alpha\beta} | B \rangle \right] = 0.
\end{equation}
In the Heisenberg picture, operators evolve in spacetime while the background state $|B\rangle$ remains static and is specified by the classical metric tensor of the underlying Riemannian manifold:
\begin{equation}\label{eq:state}
|B[g_{\mu\nu}; x^{\mu}]\rangle,
\end{equation}
where $g_{\mu\nu}(x^{\mu})$ represents the classical background metric tensor and $x^{\mu}$ denotes the spacetime coordinates.

In this work, we study a preinflationary model within a spatially flat Friedmann--Lema\^{\i}tre--Robertson--Walker (FLRW) framework, where the complex temporal coordinate $\tau(t)=c\int e^{i\chi(t)}dt$ approaches the standard cosmic time $\tau \to c\,t$ asymptotically as $\chi(t)\to 0$.

Switching to the Schr\"odinger representation, the dynamical evolution of the quantum state induced by a local deformation of the spacetime manifold along the scale parameter $S(x^{\mu})=\left[g_{\alpha\beta}\, x^{\alpha}x^{\beta}\right]^{1/2}$ is governed by
\begin{equation}
i\hbar \,\frac{\hat{\delta}}{\delta S} |B[g_{\mu\nu}; x^{\alpha}]\rangle =\bar{U}^{\alpha} \, \hat{P}_{\alpha}\, |B[g_{\mu\nu};x^{\alpha}]\rangle.
\end{equation}
By expressing the functional derivative as $\frac{\hat{\delta}}{\delta S}=\bar{U}^{\alpha} \frac{\hat{\delta}}{\delta x^{\alpha}}$, this relation reduces to
\begin{equation}\label{sch1}
i\hbar \frac{\hat{\delta}}{\delta x^{\alpha}} |B[g_{\mu\nu}; x^{\alpha}]\rangle = \hat{P}_{\alpha}\, |B[g_{\mu\nu}; x^{\alpha}]\rangle,
\end{equation}
where $\hat{P}_{\alpha}$ corresponds to the canonical quantum momentum associated with each coordinate $x^{\alpha}$.

The boundary terms in Eq.~\eqref{delta0} capture underlying quantum geometrical fluctuations,
\begin{equation}\label{RR}
\delta\Theta \equiv \langle B | \delta\hat{\Theta} | B \rangle = \langle B | g^{\alpha\beta} \delta\hat{R}_{\alpha\beta} | B \rangle,
\end{equation}
where the variations in the Ricci tensor are sourced geometrically \cite{ricci1,ricci-flow}:
\begin{equation}\label{fff}
\delta\hat{R}_{\alpha\beta} = \lambda(x^\mu) \delta\hat{g}_{\alpha\beta}.
\end{equation}
The relativistic Ricci flow \cite{ricci-flow} operates on a 4D hyperbolic manifold $H(1,3)$ and leaves the Einstein equations invariant, but with an $x^{\nu}$-dependent parameter $\lambda(x^{\nu})$. This necessitates introducing an extended manifold, in which the metric tensor has nonzero covariant derivative: $g_{\mu\nu\|\alpha}\neq 0$ [see later Eq.~\eqref{gg}].

Using the identity $\delta(g_{\alpha\beta} g^{\alpha\beta}) = 0$, substituting Eq.~\eqref{fff} into Eq.~\eqref{delta0} absorbs the boundary variations into an effective set of modified Einstein field equations:
\begin{equation}\label{ein}
R_{\alpha\beta} - g_{\alpha\beta} \left[ \frac{1}{2} R + \lambda(x^\mu) \right] = -\kappa T_{\alpha\beta},
\end{equation}
where $T_{\alpha\beta} = \langle B | \hat{T}_{\alpha\beta} | B \rangle$ and
\begin{equation}
R_{\alpha\beta} \equiv R^{\nu}{}_{\alpha\beta\nu}= \left.\Gamma^{\nu}_{\alpha\nu}\right._{,\beta}-\left.\Gamma^{\nu}_{\alpha\beta}\right._{,\nu} + \Gamma^{\nu}_{\beta\mu} \Gamma^{\mu}_{\nu\alpha}-
 \Gamma^{\mu}_{\mu\nu}\,\Gamma^{\nu}_{\alpha\beta} ,
\end{equation}
where $(...)_{,\beta}$ denotes the partial derivative of $(...)$ with respect to $x^{\beta}$.

Thus, the ansatz \eqref{fff} preserves the structural form of Einstein's equations under variation.

\subsection{Quantum connections, extended covariant derivatives, and the cosmological parameter}\label{sec:math}

To describe the extended manifold, we establish connection variations that capture geometric deviations from the classical Riemannian background induced by quantum gravity \cite{qg1,qg2,qg3,qg4,qg5,qg6}.

We define the connection variations in terms of quantum geometric fields $\hat{\Omega}^\alpha$:
\begin{equation}\label{uch}
\delta\hat{\Gamma}^\alpha{}_{\beta\nu} = b \, \hat{\Omega}^\alpha g_{\beta\nu},
\end{equation}
which measure the quantum displacement from the Levi-Civita background. Following an extended Palatini formulation \cite{pal, capozziello, sotiriou10, felice10}, the variation of the Ricci tensor becomes\footnote{Here $\left( ...\right)_{\| \beta}$ denotes the covariant derivative of $\left( ...\right)$ on the extended manifold, given explicitly in Eq.~\eqref{uau}.}:
\begin{equation}
\delta\hat{R}_{\alpha\beta} = b \left[ \left(\delta\hat{\Gamma}^\mu{}_{\alpha\mu}\right)_{\|\beta} - \left(\delta\hat{\Gamma}^\mu{}_{\alpha\beta}\right)_{\|\mu} \right].
\end{equation}

For a general mixed tensor field $\hat{\Upsilon}^{\alpha_1\dots\alpha_n}_{\beta_1\dots\beta_m}$, the covariant derivative on the extended manifold takes the form \cite{p2}:
\begin{align}\label{uau}
\hat{\Upsilon}^{\alpha_1\dots\alpha_n}_{\beta_1\dots\beta_m \|\mu} &= \hat{\nabla}_\mu \hat{\Upsilon}^{\alpha_1\dots\alpha_n}_{\beta_1\dots\beta_m}
+ \sum_{i=1}^n \delta\hat{\Gamma}^{\alpha_i}_{\nu\mu} \hat{\Upsilon}^{\alpha_1\dots\nu\dots\alpha_n}_{\beta_1\dots\beta_m}
- \sum_{i=1}^m \delta\hat{\Gamma}^\nu_{\mu\beta_i} \hat{\Upsilon}^{\alpha_1\dots\alpha_n}_{\beta_1\dots\nu\dots\beta_m} \nonumber \\
&\quad - \eta \sum_{i=1}^{n-1} \left( \hat{\Upsilon}^{\alpha_1\dots\alpha_n}_{\beta_1\dots\beta_m} \hat{\Omega}_\mu + \hat{\Omega}_\mu \hat{\Upsilon}^{\alpha_1\dots\alpha_n}_{\beta_1\dots\beta_m} \right)
 + \eta \sum_{i=1}^{m-1} \left( \hat{\Upsilon}^{\alpha_1\dots\alpha_n}_{\beta_1\dots\beta_m} \hat{\Omega}_\mu + \hat{\Omega}_\mu \hat{\Upsilon}^{\alpha_1\dots\alpha_n}_{\beta_1\dots\beta_m} \right).
\end{align}
The final terms in Eq.~\eqref{uau} capture self-interactions between the tensor field and the underlying extended geometry. The parameter $\eta$ governs quantum corrections, while $b = \zeta\eta$ characterizes classical fluctuations.

The quantum variation along a direction $\bar{U}^\mu$ is then defined as:
\begin{equation}
\delta\hat{\Upsilon}^{\alpha_1\dots\alpha_n}_{\beta_1\dots\beta_m} = \left( \hat{\Upsilon}^{\alpha_1\dots\alpha_n}_{\beta_1\dots\beta_m \|\mu} \right) \bar{U}^\mu.
\end{equation}
Applying this to the background metric gives:
\begin{equation}\label{gg}
\hat{g}_{\beta\alpha\|\nu} = \nabla_\nu g_{\beta\alpha} - b \left( g_{\beta\nu} \hat{\Omega}_\alpha + \hat{\Omega}_\beta g_{\alpha\nu} \right) + 2\eta \hat{\Omega}_\nu g_{\alpha\beta},
\end{equation}
which leads to metric variations $\delta\hat{g}_{\alpha\beta} = b^{-1} (\hat{g}_{\alpha\beta})_{\|\mu} \bar{U}^\mu$ and $\delta\hat{g}^{\alpha\beta} = b^{-1} (\hat{g}^{\alpha\beta})_{\|\mu} \bar{U}^\mu$.

Defining the dressed metric $\bar{g}_{\alpha\beta} = g_{\alpha\beta} + \delta g_{\alpha\beta}$ (with expectation value $\delta g_{\alpha\beta} = \langle B | \delta\hat{g}_{\alpha\beta} | B \rangle$), the modified metric components can be expressed as \cite{p2}:
\begin{equation}\label{covg}
\bar{g}_{\alpha\beta} = g_{\alpha\beta} \left[ 1 + \frac{2(\theta(\zeta)-1)}{\zeta} \right] - 2\bar{U}_\alpha \bar{U}_\beta,
\end{equation}
where $g_{\alpha\beta}\bar{U}^\alpha \bar{U}^\beta = \theta(\zeta)-1$, and
\begin{equation}\label{tet}
\theta(\zeta) = \frac{3\zeta - 4 + \sqrt{9\zeta^2 - 8\zeta}}{4(\zeta-1)}.
\end{equation}
The components of the relativistic velocity are solutions of the geodesic equations on the extended manifold: $\delta \bar{U}^{\alpha}=0$, or \cite{p2}
\begin{equation}\label{geo}
\frac{d \bar{U}^{\alpha}}{d S} + \Gamma^{\alpha}_{\mu\nu} \,\bar{U}^{\mu}\,\bar{U}^{\nu} = \left[ \eta-b\right] \,\left[\theta(\zeta)-1\right]\,\bar{U}^{\alpha}.
\end{equation}
Furthermore, the contravariant components of the metric tensor with geometric quantum corrections are the components of the inverse matrix, $\bar{g}^{\alpha\beta} = (\bar{g}^{-1})^{\alpha\beta}$, preserving the four-dimensional trace $\bar{g}_{\alpha\beta}\bar{g}^{\alpha\beta} = 4$. This framework defines a physical Riemannian manifold with effective four-velocity $u^\alpha$, normalized as $\bar{g}_{\alpha\beta} u^\alpha u^\beta = 1$ \cite{pp}. The relativistic velocities $u^\alpha$ are solutions of the geodesic equation
\begin{equation}\label{geo2}
\frac{d {u}^{\alpha}}{d S} + \bar{\Gamma}^{\alpha}_{\mu\nu} \,{u}^{\mu}\,{u}^{\nu} =0,
\end{equation}
and must be distinguished from $\bar{U}^{\alpha}$. Here $\bar{\Gamma}^{\alpha}_{\beta\nu}= \frac{1}{2}\, \bar{g}^{\alpha\mu} \left[\bar{g}_{\mu\beta,\nu} + \bar{g}_{\nu\mu,\beta} - \bar{g}_{\beta\nu,\mu}\right]$.

\subsection{Decomposition of geometric tensor fluctuations}\label{sec:decomp}

We decompose the geometric tensor fluctuations $\delta\hat\Psi_{\alpha\beta}$ into irreducible parts,
\begin{equation}\label{eq:decomp}
\delta\hat\Psi_{\alpha\beta}=\hat h^{TT}_{\alpha\beta}+\frac{1}{2\,b^2} \left(\bar\nabla_{\alpha}\hat \Omega_{\beta}+ \bar\nabla_{\beta}\hat \Omega_{\alpha}\right) +\frac{1}{4}\,\bar g_{\alpha\beta}\,\hat{\sigma},
\qquad \hat\sigma\equiv \bar g^{\alpha\beta}\delta\hat\Psi_{\alpha\beta}.
\end{equation}
The tensor modes $\hat h^{TT}_{\alpha\beta}$ are transverse and traceless, so that they satisfy the conditions $\bar{g}^{\alpha\beta}\hat h^{TT}_{\alpha\beta}=0$ and $\bar{\nabla}^{\alpha}\hat h^{TT}_{\alpha\beta}=0$. Furthermore, $\bar\nabla_{\alpha} \hat\Omega^{\alpha}=0$, and therefore the trace $\bar{g}^{\alpha\beta}\delta\hat\Psi_{\alpha\beta}=\hat\sigma$ is entirely isolated within the scalar sector.

\subsection{Quantum fluctuations of the scalar and vector fields}\label{sec:cosmo}

Evaluating the flow expectation value under the relativistic Ricci flow constraint \eqref{fff} yields:
\begin{equation}
\langle B | g^{\alpha\beta} \delta\hat{R}_{\alpha\beta} | B \rangle = \lambda(x^\mu) g^{\alpha\beta} \langle B | \delta\hat{g}_{\alpha\beta} | B \rangle.
\end{equation}
Assuming state expectation values $\langle B | \hat{\sigma}^\mu | B \rangle = \bar{U}^\mu$ and $\langle B | \hat{\sigma}_\mu | B \rangle = \bar{U}_\mu$ (with $\hat{\sigma}_\alpha \equiv \hat{\partial}_\alpha \hat{\sigma}$)\footnote{In general, the partial derivative of a quantum scalar field $\hat{\sigma}$ with respect to a coordinate $x^{\alpha}$ is denoted as $\partial_{\alpha}\hat{\sigma}\equiv \hat{\sigma}_{\alpha}$, so that $g^{\alpha\beta}\hat{\sigma}_{\alpha}=\hat{\sigma}^{\beta}$.}, we adopt the nonlocal algebra \cite{p1}:
\begin{equation}\label{m56}
\left[ \frac{\hat{\partial}}{\partial x^{\alpha}}, \hat{\sigma}_{\vec{k'}}^{\dagger} \right] = \bar{U}_\alpha \left[ \hat{\sigma}_{\vec{k}}, \hat{\sigma}_{\vec{k'}}^\dagger \right].
\end{equation}
Expanding $\hat{\sigma}(x^\mu)$ in Fourier modes:
\begin{equation}\label{fu}
\hat{\sigma}(x^\mu) = \frac{1}{(2\pi)^{3/2}} \int d^3 \vec{k} \left[ \hat{\sigma}_{\vec{k}}(x^\mu) + \hat{\sigma}_{\vec{k}}^\dagger(x^{\mu}) \right],
\end{equation}
with standard ladder operators $\langle B | [\hat{B}_{\vec{k}}, \hat{B}_{\vec{k'}}^\dagger] | B \rangle = \delta^{(3)}(\vec{k}-\vec{k}')$, the cosmological parameter takes the explicit form \cite{pp}:
\begin{equation}\label{la}
\lambda(x^\nu) = \frac{3\zeta^2\eta}{2} \left[ \frac{\eta(2\zeta+1)\langle B | \hat{\Omega}_\alpha \hat{\Omega}^\alpha | B \rangle + g^{\alpha\beta}\langle B | \nabla_\alpha \hat{\Omega}_\beta | B \rangle}{(\zeta-4)[\theta(\zeta)-1]} \right],
\end{equation}
for $\zeta\neq 0,1,4$. When only the geometric trace contributes ($\hat{\Omega}_\alpha=\hat{\sigma}_\alpha$), the expectation value of the invariant $\hat{\sigma}_\alpha \hat{\sigma}^\alpha$ on the dressed manifold is $\langle V | \bar{g}^{\alpha\beta}\hat{\sigma}_\alpha \hat{\sigma}_\beta | V \rangle = \bar{\theta}(\zeta)-1$, with \cite{p1}
\begin{equation}\label{teta}
\bar{\theta}(\zeta) = \frac{4\zeta^3 - 3\zeta^2 - 10\zeta + 8 + \sqrt{9\zeta^2-8\zeta}(2-\zeta)}{\zeta(\zeta-1)\left(\sqrt{9\zeta^2-8\zeta}-\zeta\right)}, \quad (\zeta \neq 0,1).
\end{equation}
The extended covariant derivative~\eqref{uau} was established in Ref.~\cite{p2}. On the Riemannian manifold generated by $\bar{g}_{\alpha\beta}$\footnote{On this manifold, $\bar{\nabla}_{\beta}\hat{\Omega}^{\alpha}$ denotes the covariant derivative of $\hat{\Omega}^{\alpha}$, built with the Levi-Civita connections $\bar{\Gamma}^{\alpha}_{\beta\nu}= \frac{1}{2}\, \bar{g}^{\alpha\mu} \left[\bar{g}_{\mu\beta,\nu} + \bar{g}_{\nu\mu,\beta} - \bar{g}_{\beta\nu,\mu}\right]$, and $\bar{\Box}\equiv \bar{g}^{\alpha\beta} \bar{\nabla}_{\alpha} \bar{\nabla}_{\beta}$ is the corresponding d'Alembert operator.} the cosmological parameter \eqref{la} is given by
\begin{equation}\label{la1}
\lambda(x^\nu) = \frac{3\zeta^2\eta}{2} \left[ \frac{\eta(2\zeta+1)[\bar{\theta}(\zeta)-1] + \bar{g}^{\alpha\beta}\langle V | \bar{\nabla}_\alpha \hat{\Omega}_\beta | V \rangle}{(\zeta-4)} \right].
\end{equation}
Using the background metric $\bar{g}_{\alpha\beta}$ from \eqref{covg}, which includes the fluctuations of the extended spacetime, we impose the gauge
\begin{equation}\label{gaug}
\bar{\nabla}_{\alpha}\hat{\Omega}^{\alpha}=0.
\end{equation}
The cosmological parameter \eqref{la1} then reduces to the constant
\begin{equation}\label{la2}
\lambda_0 = \frac{3(\zeta\eta)^2(2\zeta+1)}{2(\zeta-4)} \left[[\bar{\theta}(\zeta)-1]+2a \left<V\right|\hat{A}_{\mu}\hat{\sigma}^{\mu} \left|V\right> + a^2\,\left<V\right|\hat{A}_{\mu}\hat{A}^{\mu} \left|V\right>\right].
\end{equation}
The expectation values $\langle V | \hat{\Omega}^\mu | V \rangle = u^\mu$ and $\langle V | \hat{\Omega}_\mu | V \rangle = u_\mu$ refer to the quantum states $|V\rangle$ on the background manifold defined by $\bar{g}_{\alpha\beta}$.

The explicit form of the metric tensor components for the preinflationary model is \cite{anp26}
\begin{eqnarray}
\bar{g}_{00} &= &  \left(\frac{\pi a_0}{2X}\right)^2 \,\left[1-2\left[\theta(\zeta)-1\right] \left(\frac{\zeta-1}{\zeta}\right)\right], \qquad
\bar{g}_{11} =- \left(\frac{\pi a_0}{2X}\right)^2\,\left[1+\frac{2\left[\theta(\zeta)-1\right]}{\zeta}\right],  \label{g1} \\
\bar{g}_{22} &= & - \left(\frac{\pi a_0}{2X}\right)^2\,\left[1+\frac{2\left[\theta(\zeta)-1\right]}{\zeta}\right]\,\left(\frac{R}{a_0}\right)^2 , \qquad
\bar{g}_{33} = - \left(\frac{\pi a_0}{2X}\right)^2\,\left[1+\frac{2\left[\theta(\zeta)-1\right]}{\zeta}\right]\,\left(\frac{R}{ a_0}\right)^2\,\sin^2{\left(\frac{\Theta}{a_0}\right)}, \label{g2}
\end{eqnarray}
which are the covariant components of the dressed metric tensor. The coordinates are $x^0\equiv X=a_0\,\chi$, $x^1\equiv R=a_0\,r$, $x^2\equiv \Theta=a_0\,\vartheta$ and $x^3\equiv \Phi=a_0\,\phi$. The coordinates have units of length, and the components of $\bar{g}_{\mu\nu}$ are dimensionless. The action for the system described by $\bar{g}$ \eqref{g1}--\eqref{g2} is\footnote{In this framework, the Ricci curvature $\bar{R}$ is defined by using the Levi-Civita connections $\bar{\Gamma}^{\alpha}_{\beta\nu}$ of $\bar{g}_{\alpha\beta}$.}
\begin{equation}\label{I}
\bar{{\cal I}} = \int\,d^4x\,\sqrt{-\bar{g}}\,\left\{\frac{\bar{R}+ 2\lambda_0}{2\kappa}+\left<V\right|\hat{\cal L}_m\left|V\right>\right\},
\end{equation}
with $\lambda_0$ given by \eqref{la2} for the gauge \eqref{gaug}. We consider a matter Lagrangian density defined on the dressed Riemannian manifold~\eqref{g1}--\eqref{g2}. The expansion of the universe is driven by a minimally coupled quantum scalar (inflaton) field $\hat{\varphi}$ with mass $m$. Additionally, we consider free electromagnetic fields \cite{jackson99}. The Lagrangian density is
\begin{equation}\label{lagrange}
\hat{\cal L}_m\left(\hat{\varphi}, \hat{\varphi}_{,\mu}\right) = \frac{1}{2}\, \bar{g}^{\alpha\beta} \hat{\varphi}_{,\alpha}\hat{\varphi}_{,\beta} - \frac{m^2}{2}\,\hat{\varphi}^2-\frac{1}{4} \,\hat{F}^{\mu\nu}\,\hat{F}_{\mu\nu},
\end{equation}
where $\hat{\varphi}_{,\alpha}\equiv \partial_{\alpha}\hat{\varphi}$, and $\bar{g}^{\alpha\beta}=(\bar{g}^{-1})^{\alpha\beta}$ is the inverse of the metric \eqref{covg}, with $\bar{g}\equiv \det{[\bar{g}_{\alpha\beta}]}$, such that $\bar{g}_{\alpha\beta}\,\bar{g}^{\alpha\beta}=4$, and
\begin{equation}\label{newv}
\bar{g}_{\alpha\beta}\,{u}^{\alpha}\,{u}^{\beta}=1,
\end{equation}
for ${u}^{\alpha}=\frac{dx^{\alpha}}{dS}$. One particular solution to the geodesic equation \eqref{geo2} relevant to cosmology describes a comoving observer moving with $u^0(X)$ and $u^i=0$ on the manifold generated by \eqref{g1} and \eqref{g2}. Since the only connection involved is $\bar\Gamma^{0}{}_{00}=-1/X$, the geodesic equation reduces to
\begin{equation}
u^0 \frac{du^0}{d X} -\frac{1}{X} \left(u^0\right)^2=0,
\end{equation}
whose general solution is
\begin{equation}\label{uo}
u^0(X)=\pm C\,X,
\end{equation}
where $C>0$ is an integration constant fixed by the normalization condition \eqref{newv}, which for $u^i=0$ reduces to $\bar{g}_{00}\left(u^0\right)^2=u_0\,u^0=1$. Using
\begin{equation}
\bar g_{00}=\left(\frac{\pi a_0}{2X}\right)^2
\left[1-\frac{2\left[\theta(\zeta)-1\right]\left(\zeta-1\right)}{\zeta}\right]
=\frac{\pi^2 a_0^2\left(3\zeta-\sqrt{9\zeta^2-8\zeta}\right)}{8\zeta X^2},
\end{equation}
we obtain
\begin{equation}\label{C}
C=\frac{\sqrt{3\zeta+\sqrt{9\zeta^2-8\zeta}}}{\pi a_0}
=\frac{2}{\pi a_0}\left[1-\frac{2\left[\theta(\zeta)-1\right]\left(\zeta-1\right)}{\zeta}\right]^{-1/2}.
\end{equation}
Since $X(t)=a_0\frac{\pi}{2}e^{-H_0 t}$ decreases as cosmic time $t$ increases, a future-directed comoving observer ($dt/dS>0$) selects the negative branch:
\begin{equation}\label{ucero}
u^0(X)=-C X=-\frac{X\sqrt{3\zeta+\sqrt{9\zeta^2-8\zeta}}}{\pi a_0},
\qquad
u_0(X)=\bar g_{00}\,u^0(X)=-\frac{1}{C X},
\end{equation}
so that $u_0u^0=1$.

\subsection{Dynamics of quantum fields}

The effective electromagnetic field-strength operator in the Lagrangian density \eqref{lagrange}, $\hat{F}_{\mu\nu}$, is defined in terms of the non-integrable quantum derivative operator $\hat{\partial}_\mu$ [specified below in Eq.~\eqref{qa1}] as $\hat{F}_{\mu\nu} = \hat{\partial}_{\mu} \hat{A}_{\nu} - \hat{\partial}_{\nu} \hat{A}_{\mu}$, where $\hat{A}^{\mu} \equiv \left( \hat\Phi(\vec{x},\tau)/c, \,\hat{A}^i(\vec{x},\tau)\right)$ is the electromagnetic four-potential. Because $\hat{\partial}_\mu$ does not coincide with the classical coordinate derivative $\partial_\mu$, $\hat{F}_{\mu\nu}$ is not an exact classical two-form $dA$. The expectation value of the electromagnetic equations of motion is governed by $\left<V\right|\bar{\nabla}_{\mu} \hat{F}^{\mu\nu}\left|V\right>=0$, which, upon incorporating the flow field equations [see Eq. (18) in Ref.~\cite{apj24}]:
\begin{subequations}
    \begin{equation}
    \bar{ \nabla}_{\mu} \hat{\sigma}^{\mu}+ (2b+\eta) \hat{\sigma}_{\mu}\,\hat{\sigma}^{\mu} +[2-h(\zeta)](2b+\eta)\,a\,\hat{A}_{\mu}
\,\hat{\sigma}^{\mu} -\frac{2\,(b-4\eta)}{3\,b^2} \,{\lambda}_0\,u_{\mu}\, \hat{\sigma}^{\mu}=0, \label{18}
    \end{equation}
    \begin{equation}
    \bar{ \nabla}_{\mu} \hat{A}^{\mu} + (2b+\eta) \,a\, \hat{A}^{\mu} \hat{A}_{\mu}+h(\zeta)\,(2b+\eta)\,\hat{A}_{\mu}
\,\hat{\sigma}^{\mu} = \frac{2\,(b-4\eta)}{3\,b^2} \,{\lambda}_0\,u_{\mu}\hat{ A}^{\mu}, \label{19}
    \end{equation}
\end{subequations}
for the dimensionless function $h(\zeta)=2(3\zeta+1)/(2\zeta+1)$, yields
\begin{eqnarray}
\left<V\right|\bar{\Box} \hat{A}^{\alpha} + \bar{g}^{\alpha\nu}\,\bar{R}_{\nu\mu}\,\hat{A}^{\mu}\left|V\right>
&=& \frac{2(\zeta-4)}{3\eta\zeta^2}\,\left<V\right|\bar{\nabla}^{\alpha}\left({\lambda}_0\,{u}_{\mu}\,\hat{A}^{\mu}\right)\left|V\right>
- \eta (2\zeta+1)\,a\,\left<V\right|\bar{\nabla}^{\alpha} \left( \hat{A}^{\mu} \hat{A}_{\mu}\right)\left|V\right> \nonumber \\
&& -\,h(\zeta)\,\eta(2\zeta+1)\,\left<V\right|\bar{\nabla}^{\alpha}\left(\hat{A}_{\mu}\hat{\sigma}^{\mu}\right)\left|V\right> \equiv \left<V\right|\hat{J}^\alpha_{\rm eff}\left|V\right>,\label{wea}
\end{eqnarray}
where $h(\zeta)$ optimizes the coupling between $\hat{A}_{\mu}$ and $\hat{\sigma}^{\mu}$, and the right-hand side of Eq.~\eqref{wea} acts as an effective geometric current $\hat{J}^\alpha_{\rm eff}$ sourcing the electromagnetic fluctuations. Adding Eq.~\eqref{18} to $a$ times Eq.~\eqref{19} gives the flow equation for the total field $\hat{\Omega}^{\mu}=\hat{\sigma}^{\mu}+a\,\hat{A}^{\mu}$, and the gauge \eqref{gaug} reads $\langle V|\bar{\nabla}_{\mu}\hat{\sigma}^{\mu}|V\rangle + a\,\langle V|\bar{\nabla}_{\mu}\hat{A}^{\mu}|V\rangle=0$, which does not require each divergence to vanish separately. Taking expectation values of \eqref{18} and \eqref{19}, with $\langle V|\hat{A}^{\mu}|V\rangle=0$, $\langle V|\hat{\sigma}^{\mu}|V\rangle=u^{\mu}$, $u_\mu u^\mu=1$ and $\lambda_0$ given by \eqref{la2}, we obtain
\begin{eqnarray}
&& \langle V|\bar{\nabla}_{\mu}\hat{\sigma}^{\mu}|V\rangle
= \eta(2\zeta+1)\,a\left[h(\zeta)\,\langle V|\hat{A}_{\mu}\hat{\sigma}^{\mu}|V\rangle
+ a\,\langle V|\hat{A}_{\mu}\hat{A}^{\mu}|V\rangle\right], \label{18-1}\\
&& \langle V|\bar{\nabla}_{\mu}\hat{A}^{\mu}|V\rangle
= -\eta(2\zeta+1)\left[a\,\langle V|\hat{A}_{\mu}\hat{A}^{\mu}|V\rangle
+ h(\zeta)\,\langle V|\hat{A}_{\mu}\hat{\sigma}^{\mu}|V\rangle\right]. \label{19-1}
\end{eqnarray}
Since the early universe is neutral, $\langle V|\hat{A}^{\mu}|V\rangle=0$, so $\langle V|\hat{\Omega}^{\mu}|V\rangle=\langle V|\hat{\sigma}^{\mu}|V\rangle=u^{\mu}$. For $\lambda_0$ in Eq.~\eqref{la2} to depend only on $\langle V|\hat{\sigma}_{\mu}\hat{\sigma}^{\mu}|V\rangle$, the electromagnetic contributions to $\langle V|\hat{\Omega}_{\mu}\hat{\Omega}^{\mu}|V\rangle$ must cancel: $2a\,\langle V|\hat{A}_{\mu}\hat{\sigma}^{\mu}|V\rangle+a^2\,\langle V|\hat{A}_{\mu}\hat{A}^{\mu}|V\rangle=0$. Therefore, for $b=\zeta\eta$,
\begin{equation}\label{19-2}
\lambda_0 =\frac{3(\zeta\eta)^2\,(2\zeta+1)\,\left[\bar{\theta}(\zeta)-1\right] }{2(\zeta-4)}, \qquad
\langle V |\hat{A}_{\mu} \hat{A}^{\mu} | V \rangle = -\frac{2}{a}\,\langle V | \hat{A}_{\mu} \hat{\sigma}^{\mu}| V \rangle,
\end{equation}
where $\langle V | \bar{g}_{\mu\nu}\,\hat{\sigma}^{\mu}\,\hat{\sigma}^{\nu} | V \rangle  =\bar{\theta}(\zeta)-1$. Eqs.~\eqref{18-1} and \eqref{19-1} then reduce to
\begin{equation}\label{19-3}
\langle V|\bar{\nabla}_{\mu}\hat{\sigma}^{\mu}|V\rangle
= -(2-h(\zeta))\,\eta(2\zeta+1)\,a\,\langle V|\hat{A}_{\mu}\hat{\sigma}^{\mu}|V\rangle, \qquad
\langle V|\bar{\nabla}_{\mu}\hat{A}^{\mu}|V\rangle
= (2-h(\zeta))\,\eta(2\zeta+1)\,\langle V|\hat{A}_{\mu}\hat{\sigma}^{\mu}|V\rangle .
\end{equation}
We define the coupling between the electromagnetic fields $\hat{A}^{\mu}$ and the geometric fluctuations $\hat{\sigma}^{\mu}$ through
\begin{equation}\label{sia}
a\,\langle V | \hat{A}_{\mu}\,\hat{\sigma}^{\mu} | V \rangle =-\frac{\xi^2}{2}\,\langle V | \hat{\sigma}_{\mu}\,\hat{\sigma}^{\mu} | V \rangle,
\end{equation}
where $\xi^2=\xi^{\lambda}\xi_{\lambda}$ is the squared dimensionless coupling constant related to $\xi^{\lambda}=e^{\lambda}_{\mu}\,u^{\mu}$. Defining $\langle V|\hat{\phi}\hat{\phi}|V\rangle\equiv\langle V|\hat{A}_{\mu}\hat{A}^{\mu}|V\rangle$, Eqs.~\eqref{19-2} and \eqref{sia} give
\begin{equation}\label{phiphi0}
\langle V| \hat{\phi} \hat{\phi} |V \rangle =\frac{\xi^2}{a^2} \left[\bar{\theta}(\zeta)-1\right].
\end{equation}

\subsection{Calculation of $\left<V\right|\hat{E}^i\left|V\right>$ and $\left<V\right|\hat{B}^i\left|V\right>$}

The gauge field $\hat{A}^{\alpha}(x^\mu)$ is quantized covariantly by expanding it in a basis of mode functions $\Phi_{\vec{k}}(x^\mu)$:
\begin{equation}
    \hat{A}^{\alpha}(x^\mu)=\frac{1}{(2\pi)^{3/2}}\sum_{\lambda=0}^{3}\int d^{3}{\vec{k}}
    \left[
        \hat{A}^{\alpha}_{{\vec{k}},\lambda}(x^\mu)
        +
        \left(\hat{A}^{\alpha}_{{\vec{k}},\lambda}(x^\mu)\right)^{\!\dagger}
    \right],
    \label{eq:modeexpansion}
\end{equation}
with $\lambda = 0,1,2,3$ labeling the four polarization states. Each mode is factorized according to
\begin{equation}
    \hat{A}^{\alpha}_{{\vec{k}},\lambda}(x^\mu)
    =
    e^{\alpha\,\lambda}\,\hat{C}_{{\vec{k}},\lambda}\,\Phi_{\vec{k}}(x^\mu),
    \qquad
    \left(\hat{A}^{\alpha}_{{\vec{k}},\lambda}\right)^{\!\dagger}(x^\mu)
    =
    \left(e^{\alpha\,\lambda}\right)^{*}
    \hat{C}^{\dagger}_{{\vec{k}},\lambda}\,\Phi^{*}_{\vec{k}}(x^\mu),
    \label{eq:modefactorization}
\end{equation}
where $e^\alpha_\lambda$ is the polarization four-vector, $\hat{C}_{{\vec{k}},\lambda}$ and $\hat{C}^{\dagger}_{{\vec{k}},\lambda}$ are the annihilation and creation operators, and $\Phi_{\vec{k}}(x^\mu)$ are scalar functions. In spherical coordinates the operators $\hat{C}_{\vec{k}}=\hat C_{klm}$ and $\hat{C}^{\dagger}_{\vec{k}}=\hat C_{klm}^{\dagger}$ satisfy
\begin{eqnarray}\label{algC}
&& \left[\hat C_{klm},\;\hat C_{k'l'm'}^{\dagger}\right]= \frac{(2l+1)}{4\pi} \frac{(l-m)!}{(l+m)!} \;\delta ({k}-{k'})\, \delta_{ll'}\,\delta_{mm'},\\
&& \left[\hat C_{klm},\;\hat C_{k'l'm'}\right]=
\left[\hat C_{klm}^{\dagger},\;\hat C_{k'l'm'}^{\dagger}\right]=0,
\end{eqnarray}
with $e^{\alpha\,\lambda}\,e_{\alpha}^{\,\,\,\lambda'} = \,\bar{g}^{\lambda\lambda'}$ and $e^{0\,\lambda}\,e_{i}^{\,\,\,\lambda'} = 0$. The field operators $\hat{\sigma}_{\vec{k}}(x^{\mu})=\hat{B}_{\vec{k}}\,{\sigma}(k,x^{\mu})$ and $\hat{\sigma}^{\dagger}_{\vec{k}}(x^{\mu})=\hat{B}^{\dagger}_{\vec{k}}\,{\sigma}^*(k,x^{\mu})$ satisfy $\langle V|[\hat{B}_{\vec{k}},\hat{B}^{\dagger}_{\vec{k'}}]|V\rangle=\delta^{(3)}(\vec{k}-\vec{k'})$.

The electromagnetic sector is analyzed using the nonlinear algebraic conditions (incorporating the canonical factor $i$ consistent with Eq.~\eqref{sch1}):
\begin{eqnarray}
&& \left< V\right|\hat\partial_{\alpha} \hat{A}^{\beta}({x'}^{\mu})\left|V\right> = i\,b\,a\,\left<V\right| \hat{A}_{\alpha}({x}^{\mu})\hat{A}^{\beta}({x'}^{\mu})\left|V\right>, \label{qa1} \\
&& \left< V \right|\bar\nabla^{\alpha}\left( \hat{A}^{\mu}({x}'^{\mu})\hat{A}_{\mu}({x}''^{\mu})\right)\left|V\right>
= i\,b\,\bar{g}^{\alpha\beta} u_{\beta} \left<V\right| \hat{\phi}(x^{\mu},{x}''^{\mu})\,\hat{\phi}({x}^{\mu},{x'}^{\mu})\left|V\right>, \label{qa2} \\
&& \left<V\right|\hat{\partial}_{\beta}\hat{\sigma}({x'}^{\mu})\left|V\right> = b^2\,u_{\beta} \,\left<V\right|\hat{\sigma}(x^{\mu})\,\hat{\sigma}({x'}^{\mu})\left|V\right>. \label{qa3}
\end{eqnarray}
For free electromagnetic fields propagating in the $1$-direction, we impose
\begin{eqnarray}
\left<V\right| \hat{A}_{1}(x^{\mu})\hat{A}^{1}(x'^{\mu})\left|V\right>&=&0,\label{pep} \\
\left<V\right| \hat{A}_{0}(x^{\mu})\hat{A}^{1}(x'^{\mu})\left|V\right>&=&0, \qquad \left<V\right| \hat{A}_{1}(x^{\mu})\hat{A}^{0}(x'^{\mu})\left|V\right>=0, \label{pep1} \\
\left<V\right| \hat{A}_{0}(x^{\mu})\hat{A}^{2}(x'^{\mu})\left|V\right>&=&0, \qquad \left<V\right| \hat{A}_{2}(x^{\mu})\hat{A}^{0}(x'^{\mu})\left|V\right>=0, \label{pep2} \\
\left<V\right| \hat{A}_{2}(x^{\mu})\hat{A}^{3}(x'^{\mu})\left|V\right>&=&0, \qquad \left<V\right| \hat{A}_{3}(x^{\mu})\hat{A}^{2}(x'^{\mu})\left|V\right>=0. \label{pep3}
\end{eqnarray}
For the dressed metric~\eqref{g1}--\eqref{g2}, the Ricci tensor satisfies $\bar{R}_{\nu\mu}=-(3/A_t)\bar{g}_{\nu\mu}$, so the curvature term $\langle V|\bar{g}^{\alpha\nu}\bar{R}_{\nu\mu}\hat{A}^\mu|V\rangle=-(3/A_t)\langle V|\hat{A}^\alpha|V\rangle=0$ vanishes identically. Using Eqs.~\eqref{qa1}--\eqref{qa2} and \eqref{19-2}, the common factor $i\,b\,a$ cancels across all terms and the component equations derived from Eq.~\eqref{wea} read
\begin{eqnarray}
2\bar{g}^{00}\,\bar{\Gamma}^{0}_{00}\,\langle\hat{A}_{0}\hat{A}^{0}\rangle
    &+& 2\bar{g}^{22}\,\bar{\Gamma}^{0}_{22}\,\langle\hat{A}_{2}\hat{A}^{2}\rangle
    +2\bar{g}^{33}\,\bar{\Gamma}^{0}_{33}\,\langle\hat{A}_{3}\hat{A}^{3}\rangle
    -K(X)\,\langle\hat{A}_{0}\hat{A}^{0}\rangle  \nonumber \\
&=& \frac{1}{3\eta \zeta^{2}}(2\zeta-8)\lambda_0\, u_{0}\bar{g}^{00}\langle\hat{A}_{0}\hat{A}^{0}\rangle
- \eta (2\zeta+1)\,\left(\frac{2-h(\zeta)}{2}\right) u^{0}\,\langle\hat\phi\hat\phi\rangle, \label{em0}\\
2\bar{g}^{22}\,\bar{\Gamma}^{1}_{22}\,\langle\hat{A}_{2}\hat{A}^{2}\rangle
    &+& 2\bar{g}^{33}\,\bar{\Gamma}^{1}_{33}\,\langle\hat{A}_{3}\hat{A}^{3}\rangle
    -\bar{g}^{33}\,\bar{\Gamma}^{2}_{33}\,\langle\hat{A}_{2}\hat{A}^{1}\rangle
    =0, \label{em1} \\
2\bar{g}^{11}\,\bar{\Gamma}^{2}_{21}\,\langle\hat{A}_{1}\hat{A}^{2}\rangle
&+& 2\bar{g}^{22}\,\bar{\Gamma}^{2}_{12}\,\langle\hat{A}_{2}\hat{A}^{1}\rangle
    +2\bar{g}^{33}\,\bar{\Gamma}^{2}_{33}\,\langle\hat{A}_{3}\hat{A}^{3}\rangle
    \nonumber\\
&& -\bar{g}^{22}\,\bar{\Gamma}^{1}_{22}\,\langle\hat{A}_{1}\hat{A}^{2}\rangle
    -\bar{g}^{33}\,\bar{\Gamma}^{1}_{33}\,\langle\hat{A}_{1}\hat{A}^{2}\rangle
    -\bar{g}^{33}\,\bar{\Gamma}^{2}_{33}\,\langle\hat{A}_{2}\hat{A}^{2}\rangle
    =0, \label{em2} \\
2\bar{g}^{00}\,\bar{\Gamma}^{3}_{30}\,\langle\hat{A}_{0}\hat{A}^{3}\rangle
&+& 2\bar{g}^{11}\,\bar{\Gamma}^{3}_{31}\,\langle\hat{A}_{1}\hat{A}^{3}\rangle
    +2\bar{g}^{33}\,\bar{\Gamma}^{3}_{03}\,\langle\hat{A}_{3}\hat{A}^{0}\rangle
    +2\bar{g}^{33}\,\bar{\Gamma}^{3}_{13}\,\langle\hat{A}_{3}\hat{A}^{1}\rangle
    -K(X)\,\langle\hat{A}_{0}\hat{A}^{3}\rangle
    \nonumber\\
& - &\bar{g}^{22}\bar{\Gamma}^{1}_{22}\langle\hat{A}_{1}\hat{A}^{3}\rangle
    -\bar{g}^{33}\bar{\Gamma}^{1}_{33}\langle\hat{A}_{1}\hat{A}^{3}\rangle
    =\frac{1}{3\eta \zeta^{2}}(2\zeta-8)\lambda_0\, u_{0}\,\bar{g}^{33}\,\langle\hat{A}_{3}\hat{A}^{0}\rangle, \label{em3}
\end{eqnarray}
with $K(X)= \bar{g}^{00}\,\bar{\Gamma}^0_{00}+ \bar{g}^{11}\,\bar{\Gamma}^0_{11}+ \bar{g}^{22}\,\bar{\Gamma}^0_{22}+\bar{g}^{33}\,\bar{\Gamma}^0_{33}$.

To enforce Hermiticity of the gauge field operators ($\hat{A}_\mu^\dagger = \hat{A}_\mu$) in the coincident limit $x' \to x$, the two-point correlators $C_{\mu\nu} \equiv \langle V|\hat{A}_\mu \hat{A}_\nu|V\rangle$ must satisfy $C_{\mu\nu}^* = C_{\nu\mu}$. We therefore decompose each off-diagonal correlator into its real symmetric and imaginary antisymmetric parts:
\begin{equation}\label{eq:herm_decomp}
C_{\mu\nu} = S_{\mu\nu} + i\,A_{\mu\nu}, \qquad C_{\nu\mu} = S_{\mu\nu} - i\,A_{\mu\nu}, \qquad (S_{\mu\nu}, A_{\mu\nu} \in \mathbb{R}),
\end{equation}
while the diagonal components $\langle \hat{A}_2\hat{A}^2\rangle$ and $\langle \hat{A}_3\hat{A}^3\rangle$ are strictly real. Writing the dressed metric components as $\bar{g}_{00} = A_t/X^2$ and $\bar{g}_{11} = -B_s/X^2$, with $A_t = (\pi a_0/2)^2[1 - 2(\theta-1)(\zeta-1)/\zeta]$ and $B_s = (\pi a_0/2)^2[1 + 2(\theta-1)/\zeta]$, we separate Eqs.~\eqref{em1}--\eqref{em2} into their real and imaginary parts.

The imaginary parts of Eqs.~\eqref{em1} and \eqref{em2} yield
\begin{equation}
-\frac{X^4 a_0}{B_s^2 R^2 \tan(\Theta/a_0)}\,A_{12} = 0, \qquad \frac{2 X^4 a_0^2}{B_s^2 R^3}\,A_{12} = 0,
\end{equation}
which uniquely require $A_{12} = 0$. Consequently, $C_{12} = C_{21} = S_{12} \in \mathbb{R}$ is purely symmetric. Defining
\begin{equation}
S(\zeta) = \sqrt{3\zeta + \sqrt{9\zeta^2 - 8\zeta}}, \qquad \sqrt{A_t} = \frac{\pi a_0}{S(\zeta)} = C^{-1},
\end{equation}
and solving the real parts of Eqs.~\eqref{em1}--\eqref{em2} in terms of the transverse sum $\langle\hat{A}_2\hat{A}^2\rangle + \langle\hat{A}_3\hat{A}^3\rangle = f(\eta,\zeta,a_0)\langle\hat{\phi}\hat{\phi}\rangle$ fixed by Eq.~\eqref{em0} with $u^0 = -C X = -X/\sqrt{A_t}$, we obtain
\begin{eqnarray}
\langle \hat{A}_2\hat{A}^2\rangle &=& \frac{2}{3}\left[1 - 6\tan^2\!\left(\frac{\Theta}{a_0}\right)\right] f(\eta,\zeta,a_0)\,\langle\hat{\phi}\hat{\phi}\rangle, \label{eq:A2A2} \\
\langle \hat{A}_3\hat{A}^3\rangle &=& \frac{1}{3}\left[1 + 12\tan^2\!\left(\frac{\Theta}{a_0}\right)\right] f(\eta,\zeta,a_0)\,\langle\hat{\phi}\hat{\phi}\rangle, \label{eq:A3A3} \\
S_{12} &=& 2\,\bar{g}_{11}\,\frac{R}{a_0}\tan\!\left(\frac{\Theta}{a_0}\right) f(\eta,\zeta,a_0)\,\langle\hat{\phi}\hat{\phi}\rangle, \label{eq:S12}
\end{eqnarray}
where positivity of $\langle \hat{A}_2\hat{A}^2\rangle$ restricts the polar domain to $\tan(\Theta/a_0) \le 1/\sqrt{6}$ ($\Theta/a_0 \lesssim 22.2^\circ$), and the proportionality factor reads
\begin{equation}\label{eq:f_factor}
f(\eta, \zeta, a_0) = 1 - \dfrac{2 - \left(\dfrac{2-h(\zeta)}{2}\right)\dfrac{\pi a_0\,\eta\,(2\zeta+1)}{S(\zeta)}}
{6 - \dfrac{\pi a_0\,\eta\,(2\zeta+1)\,\big[\bar\theta(\zeta) - 1\big]}{S(\zeta)}}.
\end{equation}

Similarly, separating Eq.~\eqref{em3} into its real and imaginary parts yields two independent algebraic relations linking the $(0,3)$ and $(1,3)$ sectors:
\begin{eqnarray}
6 A_t X\,S_{13} + B_s R\,(L X + 6)\,S_{03} &=& 0, \label{eq:S03S13} \\
2 A_t X\,A_{13} + B_s R\,(2 - L X)\,A_{03} &=& 0, \label{eq:A03A13}
\end{eqnarray}
where $L \equiv \frac{2\zeta - 8}{3\eta\zeta^2}\lambda_0 u_0$. Unlike the $(1,2)$ sector, Eq.~\eqref{eq:A03A13} admits nonvanishing imaginary antisymmetric correlators $A_{03}, A_{13} \neq 0$ fully consistent with Hermiticity.

\subsection{Electromagnetic fields measured by the comoving observer}\label{sec:EB}

Both the dressed Levi-Civita connection $\bar{\Gamma}^\alpha_{\beta\nu}$ and the quantum connection displacement $\delta\hat{\Gamma}^\alpha_{\beta\nu} = b\,\hat{\Omega}^\alpha g_{\beta\nu}$ are symmetric in their lower indices, so the extended manifold is strictly torsion-free. However, the quantum derivative operator $\hat{\partial}_\mu$ defined through the nonlocal algebraic rule~\eqref{qa1} does not coincide with the classical coordinate derivative $\partial_\mu$. Using $\hat{F}_{\mu\nu} = \hat{\partial}_\mu \hat{A}_\nu - \hat{\partial}_\nu \hat{A}_\mu$, together with $\langle V|\hat{A}^\mu|V\rangle = 0$ and Eq.~\eqref{eq:herm_decomp}, the mean field strength is strictly real and sourced solely by the antisymmetric part $A_{\mu\nu}$:
\begin{equation}\label{eq:Fmean}
\langle V|\hat{F}_{\mu\nu}|V\rangle = i\,b\,a\left(C_{\mu\nu} - C_{\nu\mu}\right) = -2\,b\,a\,A_{\mu\nu}.
\end{equation}

Using Eqs.~\eqref{pep1}--\eqref{pep3} together with $A_{12} = 0$, we obtain
\begin{equation}\label{eq:Fzero}
\langle V|\hat{F}_{01}|V\rangle = \langle V|\hat{F}_{02}|V\rangle = \langle V|\hat{F}_{12}|V\rangle = \langle V|\hat{F}_{23}|V\rangle = 0.
\end{equation}
In particular, since $\langle\hat{F}_{12}\rangle = 0$, the $012$ component of the Bianchi identity $d\langle\hat{F}\rangle$ vanishes identically. The only nonvanishing components are
\begin{equation}\label{eq:F03F13}
\langle V|\hat{F}_{03}|V\rangle = -2\,b\,a\,A_{03}, \qquad
\langle V|\hat{F}_{13}|V\rangle = -2\,b\,a\,A_{13} = b\,a\,\frac{B_s R\,(2 - L X)}{A_t X}\,A_{03},
\end{equation}
where we used Eq.~\eqref{eq:A03A13}. Any nonvanishing component of $d\langle\hat{F}\rangle$ in the $(0,1,3)$ sector reflects the non-integrability of the quantum operator $\hat{\partial}_\mu$ (i.e., an effective geometric magnetic current) rather than spacetime torsion.

\begin{figure*}[!ht]
\centering
\includegraphics[width=\textwidth]{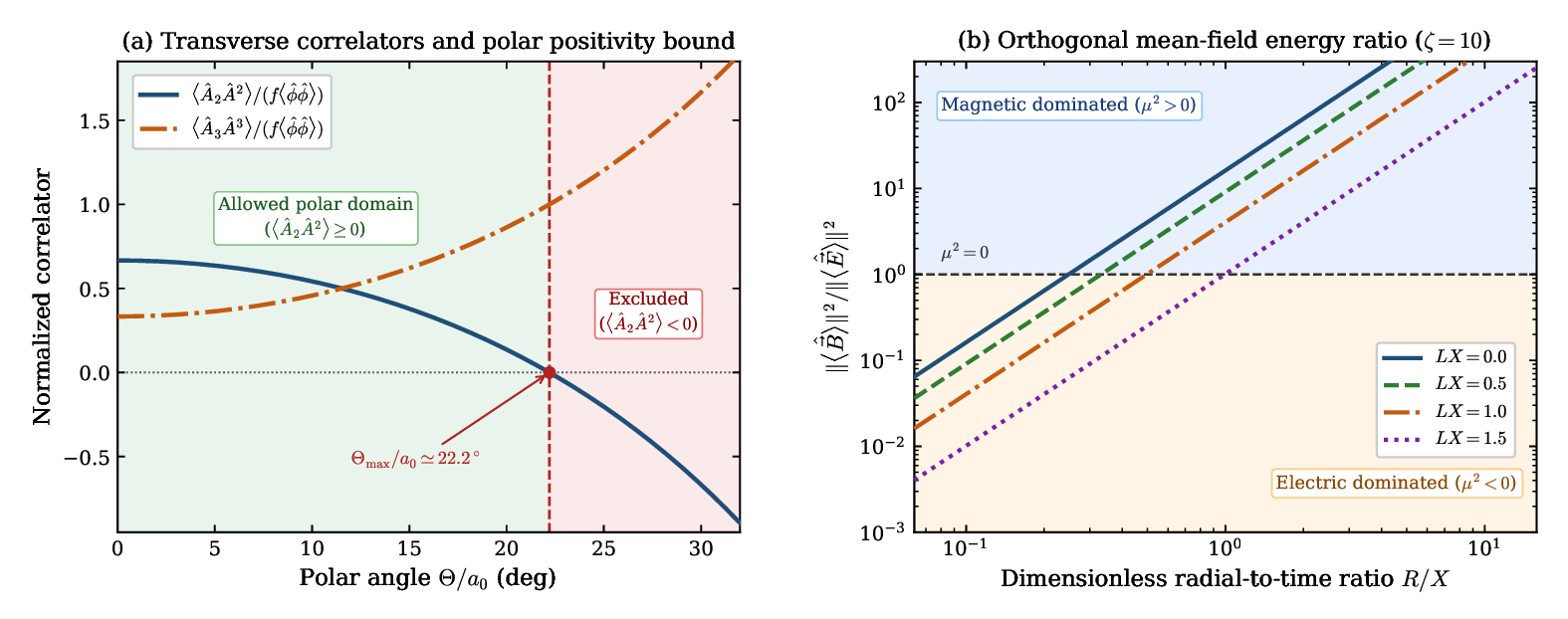}
\caption{(a) Normalized transverse electromagnetic correlators $\langle\hat{A}_2\hat{A}^2\rangle/(f\langle\hat{\phi}\hat{\phi}\rangle)$ and $\langle\hat{A}_3\hat{A}^3\rangle/(f\langle\hat{\phi}\hat{\phi}\rangle)$ from Eqs.~\eqref{eq:A2A2}--\eqref{eq:A3A3} as functions of the polar angle $\Theta/a_0$. Positivity of $\langle\hat{A}_2\hat{A}^2\rangle$ restricts the admissible domain to $\Theta/a_0 \le \arctan(1/\sqrt{6}) \simeq 22.2^\circ$ (shaded green). (b) Ratio of squared mean magnetic to electric field magnitudes $\|\langle\hat{\vec{B}}\rangle\|^2/\|\langle\hat{\vec{E}}\rangle\|^2 = (B_s/4A_t)(2-LX)^2(R/X)^2$ from Eqs.~\eqref{eq:A03A13} and \eqref{eq:EBmag} at $\zeta=10$ for representative values of $LX$, showing the transition across $\mu^2=0$ between electric-dominated ($\mu^2<0$) and magnetic-dominated ($\mu^2>0$) regimes.}
\label{fig:em_fields}
\end{figure*}

For a future-directed comoving observer $u^\mu = (u^0,0,0,0)$ with $u^0 = -C X$, the electric and magnetic fields are
\begin{equation}\label{eq:EBdef}
\hat{E}_\mu = \hat{F}_{\mu\nu}\,u^\nu, \qquad
\hat{B}^\mu = \frac{1}{2}\,\epsilon^{\mu\nu\rho\sigma}u_\nu\,\hat{F}_{\rho\sigma}, \qquad
\epsilon^{0123} = \frac{1}{\sqrt{-\bar{g}}}.
\end{equation}
From Eqs.~\eqref{eq:Fzero} and \eqref{eq:F03F13}, the mean electric field is purely azimuthal and the mean magnetic field is purely polar:
\begin{eqnarray}
\langle V|\hat{E}_3|V\rangle &=& -\langle V|\hat{F}_{03}|V\rangle\,u^0 = 2\,b\,a\,u^0\,A_{03}, \qquad \langle\hat{E}_1\rangle = \langle\hat{E}_2\rangle = 0, \label{eq:Efield} \\
\langle V|\hat{B}^2|V\rangle &=& \frac{u_0}{\sqrt{-\bar{g}}}\,\langle V|\hat{F}_{13}|V\rangle = -\frac{2\,b\,a\,u_0}{\sqrt{-\bar{g}}}\,A_{13}, \qquad \langle\hat{B}^1\rangle = \langle\hat{B}^3\rangle = 0. \label{eq:Bfield}
\end{eqnarray}
Consequently, $\langle\hat{\vec{E}}\rangle \cdot \langle\hat{\vec{B}}\rangle = 0$ (the mean electric and magnetic fields are orthogonal), and their squared magnitudes are
\begin{equation}\label{eq:EBmag}
\big\|\langle\hat{\vec{E}}\rangle\big\|^2 = \frac{4\,b^2 a^2\,A_{03}^2}{(-\bar{g}_{00}\bar{g}_{33})}, \qquad
\big\|\langle\hat{\vec{B}}\rangle\big\|^2 = \frac{4\,b^2 a^2\,A_{13}^2}{\bar{g}_{11}\bar{g}_{33}}.
\end{equation}
Keeping the mean-field contribution $\langle V|\hat{F}_{\mu\nu}\hat{F}^{\mu\nu}|V\rangle = 2(\|\langle\hat{\vec{B}}\rangle\|^2 - \|\langle\hat{\vec{E}}\rangle\|^2)$, and using Eq.~\eqref{eq:phiphi} below [where $(2\zeta+1)(2-h(\zeta))=-2\zeta$ implies $1/\langle\hat{\phi}\hat{\phi}\rangle = -\pi a_0 a^2 b/(4 S(\zeta))$], the effective interaction parameter $\mu^2$ is
\begin{equation}\label{eq:mu2}
\mu^2 = -\frac{\pi\,a_0\,a^2\,\zeta\,\eta}{2\,S(\zeta)}\left(\big\|\langle\hat{\vec{B}}\rangle\big\|^2 - \big\|\langle\hat{\vec{E}}\rangle\big\|^2\right),
\end{equation}
with its sign controlled by the ratio $(A_{13}/A_{03})^2$ fixed by Eq.~\eqref{eq:A03A13}. Since it is not a fundamental mass term derived directly from the action, we identify it as an effective interaction term rather than a physical photon mass \cite{goldhaber10}. Figure~\ref{fig:em_fields} summarizes the polar positivity domain of the transverse correlators and the crossover between electric- and magnetic-dominated regimes of $\mu^2$.

\subsection{Determination of the parameter \texorpdfstring{$\xi^2$}{xi2}}\label{sec:xi}

The coupling $\xi^2$ is fixed by the dynamics of the geometric field $\hat\sigma^\mu$ on the background manifold. Taking the expectation value of Eq.~\eqref{18}, with $\langle V|\hat\sigma^\nu|V\rangle=u^\nu$, $\langle V|\hat\sigma_\mu\hat\sigma^\mu|V\rangle=\bar\theta(\zeta)-1$ and the definition \eqref{sia}, we obtain
\begin{equation}
\bar\Gamma^\mu{}_{\nu\mu}\,u^\nu
+\eta(2\zeta+1)\left(1-\frac{2-h(\zeta)}{2}\,\xi^2\right)\left[\bar\theta(\zeta)-1\right]
-\frac{2(\zeta-4)}{3\eta\zeta^2}\,\lambda_0\,u_\mu u^\mu=0 ,
\label{eq:divsigma}
\end{equation}
where $\langle V|\partial_\mu\hat\sigma^\mu|V\rangle=0$ is used. For a comoving observer, $u^i=0$ and $u_\mu u^\mu=1$. The trace of the connection is $\bar\Gamma^{\mu}{}_{0\mu}=-4/X$, and by virtue of Eq.~\eqref{19-2} the last term equals $-\eta(2\zeta+1)[\bar\theta(\zeta)-1]$, which cancels the first term inside the parenthesis. Inserting $u^0=-C\,X$, the dependence on $X$ cancels and one obtains
\begin{equation}
\xi^2=\frac{8\,S(\zeta)}{\pi a_0\,\eta\,(2\zeta+1)\,(2-h(\zeta))\left[\bar\theta(\zeta)-1\right]}. \label{eq:xi2}
\end{equation}
Hence $\xi^2$ is a constant, independent of $X$, well defined for $h(\zeta)\neq2$.

\subsection{Sign constraints}

Physical consistency requires $\langle\hat\phi\hat\phi\rangle>0$ and a positive cosmological parameter, $\lambda_0>0$. The sign of $\xi^2$ determines the causal character of $\xi^\lambda$. The function $\bar\theta(\zeta)-1$ admits the form
\begin{equation}
\bar\theta(\zeta)-1=\frac{2\,(\zeta^2-2)\left(\zeta+\sqrt{9\zeta^2-8\zeta}\right)}
{\zeta^2\left(5\zeta-4+\sqrt{9\zeta^2-8\zeta}\right)} ,
\label{eq:thetabar-simple}
\end{equation}
which is regular at $\zeta=1$ and shows that, for $\zeta\geq8/9$, $\bar\theta(\zeta)-1$ has the sign of $\zeta^2-2$. The range $\zeta<0$ is excluded, since there $\theta(\zeta)-1<0$ and $u_0$ becomes imaginary.

From Eqs.~\eqref{phiphi0} and \eqref{eq:xi2},
\begin{equation}
\langle\hat\phi\hat\phi\rangle
=\frac{\xi^2}{a^2}\left[\bar\theta(\zeta)-1\right]
=\frac{8\,S(\zeta)}{\pi a_0\,\eta\,a^2(2\zeta+1)(2-h(\zeta))} ,
\label{eq:phiphi}
\end{equation}
so $\langle\hat\phi\hat\phi\rangle>0$ requires $\eta\,(2-h(\zeta))>0$. Since $2-h(\zeta)=-2\zeta/(2\zeta+1)<0$ for all $\zeta>0$, this positivity condition uniquely selects $\eta<0$ (and hence $\gamma=\eta(2\zeta+1)<0$, defined in Eq.~\eqref{884}). In that case $\xi^2>0$ if and only if $\bar\theta(\zeta)>1$, whereas the sign of $\lambda_0\propto\eta^2(2\zeta+1)[\bar\theta(\zeta)-1]/(\zeta-4)$ is independent of the sign of $\eta$. Furthermore, solving $\bar\theta(\zeta)=2$ numerically yields a critical threshold $\zeta_c\simeq 5.759$, above which $\bar\theta(\zeta)>2$ (with $2-\bar\theta(\zeta)<0$) inside the $\zeta>4$ branch. The signs are summarized in Table~\ref{tab:signs}.

\begin{table}[!ht]
\centering
\setlength{\tabcolsep}{8pt}
\renewcommand{\arraystretch}{1.4}
\begin{tabular}{lccccc}
\hline
Range & $\bar\theta-1$ & $2-\bar\theta$ & $\xi^2$ & $\langle\hat\phi\hat\phi\rangle$ & $\lambda_0$ \\
\hline
$8/9\leq \zeta<\sqrt2$ & $-$ & $+$ & $-$ & $+$ & $+$ \\
$\sqrt2<\zeta<4$       & $+$ & $+$ & $+$ & $+$ & $-$ \\
$4<\zeta<\zeta_c$      & $+$ & $+$ & $+$ & $+$ & $+$ \\
$\zeta>\zeta_c\simeq 5.759$ & $+$ & $-$ & $+$ & $+$ & $+$ \\
\hline
\end{tabular}
\caption{Signs of $\bar\theta-1$, $2-\bar\theta$, $\xi^2$, $\langle\hat\phi\hat\phi\rangle$ and $\lambda_0$ for $\eta<0$ [so $\eta\,(2-h(\zeta))>0$] in the admissible range of $\zeta$. Only the $\zeta>\zeta_c\simeq 5.759$ branch simultaneously satisfies $\lambda_0>0$, $\xi^2>0$, $\langle\hat\phi\hat\phi\rangle>0$, and positive tensor friction $\gamma_h=\gamma(2-\bar\theta)>0$.}
\label{tab:signs}
\end{table}

\begin{figure*}[!ht]
\centering
\includegraphics[width=\textwidth]{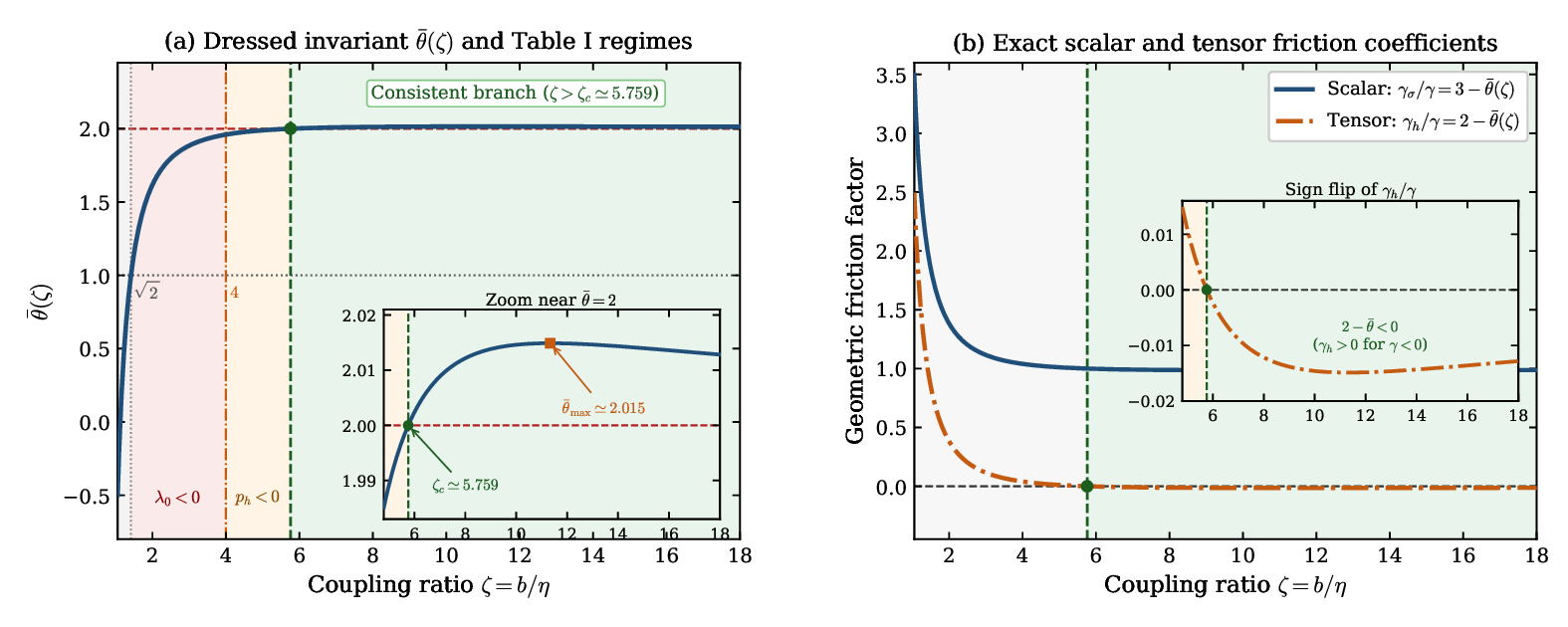}
\caption{(a) Dressed geometric invariant $\bar{\theta}(\zeta)$ from Eq.~\eqref{eq:thetabar-simple} across the four parameter regimes of Table~\ref{tab:signs}. Only the shaded branch $\zeta > \zeta_c \simeq 5.759$ (inset) simultaneously satisfies $\lambda_0>0$, $\xi^2>0$, $\langle\hat{\phi}\hat{\phi}\rangle>0$, and $\bar{\theta}(\zeta)>2$, reaching a maximum $\bar{\theta}_{\max}\simeq 2.015$ at $\zeta\simeq 11.335$. (b) Exact dimensionless geometric friction factors $\gamma_\sigma/\gamma = 3 - \bar{\theta}(\zeta)$ for the scalar trace $\delta\hat{\sigma}$ and $\gamma_h/\gamma = 2 - \bar{\theta}(\zeta)$ for the transverse-traceless tensor modes $\hat{h}^{TT}_{\alpha\beta}$. Since $\eta<0$ implies $\gamma<0$, positive tensor friction $\gamma_h>0$ occurs exclusively for $\zeta>\zeta_c$ (inset).}
\label{fig:param_branch}
\end{figure*}

Figure~\ref{fig:param_branch} illustrates the behavior of $\bar\theta(\zeta)$ across the four regimes of Table~\ref{tab:signs} together with the exact scalar and tensor geometric friction factors derived in Sections~\ref{sec:masses} and \ref{sec:tensor}.

\section{Linearized scalar and inflaton dynamics}\label{sec:masses}

Having established the dressed background metric $\bar{g}_{\alpha\beta}(\zeta)$, the future-directed comoving velocity $u^0=-CX$, and the admissible parameter branches in Section~\ref{sec:EH}, we now derive the linearized dynamics of the scalar trace fluctuation $\delta\hat{\sigma}$ and the preinflationary inflaton field $\hat{\varphi}$, obtaining the resulting scalar spectral tilt.

\subsection{Effective geometric friction of the scalar trace}\label{sec:meff}

To study the propagation of the scalar trace fluctuations $\delta\hat{\sigma}$, we linearize Eq.~\eqref{18} around the background expectation values $\langle\hat{\sigma}^\mu\rangle = u^\mu$ and $\langle\hat{A}_\mu\rangle = 0$. Writing $\hat{\sigma}^\mu = u^\mu + \bar{g}^{\mu\nu}\partial_\nu\delta\hat{\sigma}$ and $\hat{A}_\mu = \delta\hat{A}_\mu$, the quadratic and coupling terms expand as $\hat{\sigma}_\mu\hat{\sigma}^\mu \simeq u_\mu u^\mu + 2 u^\mu\partial_\mu\delta\hat{\sigma}$ and $\hat{A}_\mu\hat{\sigma}^\mu \simeq u^\mu\delta\hat{A}_\mu$.

Crucially, the linear cosmological-parameter term $-\frac{2(b-4\eta)}{3b^2}\lambda_0 u_\mu \hat{\sigma}^\mu$ in Eq.~\eqref{18} also contributes at first order. Substituting $b = \zeta\eta$ and $\lambda_0$ from Eq.~\eqref{19-2}, we have
\begin{equation}\label{884}
\frac{2(b-4\eta)}{3b^2}\lambda_0 = \gamma\,[\bar{\theta}(\zeta)-1], \qquad \gamma \equiv \eta(2\zeta+1).
\end{equation}
Subtracting the background equation, the linearized dynamics of $\delta\hat{\sigma}$ takes the form
\begin{equation}\label{eq:lin_exact}
\bar{\Box}\,\delta\hat{\sigma} + \gamma_\sigma\,u^\mu\partial_\mu\delta\hat{\sigma} = -\gamma\,[2 - h(\zeta)]\,a\,u^\mu\delta\hat{A}_\mu,
\end{equation}
where the effective scalar friction coefficient is
\begin{equation}\label{eq:gamma_sigma}
\gamma_\sigma(\zeta) \equiv \gamma\,[3 - \bar{\theta}(\zeta)].
\end{equation}
Because the flow equation depends strictly on $\hat{\sigma}_\mu = \partial_\mu\hat{\sigma}$, the trace mode $\delta\hat{\sigma}$ is protected by a shift symmetry and remains massless, propagating with geometric friction $\gamma_\sigma$.

\subsection{Inflaton modes and red spectral tilt}\label{sec:inflaton}

On the extended manifold with non-metricity~\eqref{gg}, parallel transport of the inflaton gradient $\hat{\varphi}_{,\mu}$ along the background displacement $\delta\Gamma^\mu{}_{\alpha\beta} = b\,u^\mu g_{\alpha\beta}$ modifies the minimally coupled Klein--Gordon equation derived from Eqs.~\eqref{I}--\eqref{lagrange} by an effective geometric drag term $\gamma_\varphi\,u^\mu\partial_\mu\hat{\varphi}$, yielding
\begin{equation}\label{eq:inf_eom}
\bar{\Box}\hat{\varphi} + \gamma_\varphi\,u^\mu\partial_\mu\hat{\varphi} + m^2\hat{\varphi} = 0,
\end{equation}
where $\gamma_\varphi > 0$ is an effective geometric friction parameter governing the coupling of the matter inflaton field $\hat{\varphi}$ to the extended background (independent of the pure-metric tensor friction $\gamma_h(\zeta)$ derived in Section~\ref{sec:tensor}). Expanding in spatial Fourier modes $\varphi_K(X)e^{i\vec{K}\cdot\vec{x}}$ on the spatially flat dressed metric $\bar{g}_{00} = A_t/X^2$, $\bar{g}_{ij} = -(B_s/X^2)\delta_{ij}$ with the future-directed velocity $u^0 = -X/\sqrt{A_t}$, Eq.~\eqref{eq:inf_eom} reduces to
\begin{equation}\label{eq:inf_mode}
X^2 \varphi_K'' - (p_\varphi + 2) X \varphi_K' + \left(\tilde{K}^2 X^2 + A_t m^2\right)\varphi_K = 0,
\end{equation}
where $p_\varphi \equiv \sqrt{A_t}\,\gamma_\varphi > 0$ and $\tilde{K} \equiv \sqrt{A_t/B_s}\,K$. The general solution of Eq.~\eqref{eq:inf_mode} is a linear combination of Hankel functions of the first and second kind:
\begin{equation}\label{eq:inf_gen}
\varphi_K(X) = X^{\alpha_\varphi}\left[A_1\,H_\nu^{(1)}(\tilde{K}X) + A_2\,H_\nu^{(2)}(\tilde{K}X)\right], \qquad \alpha_\varphi = \frac{3 + p_\varphi}{2}, \qquad \nu = \sqrt{\alpha_\varphi^2 - A_t m^2}.
\end{equation}
Imposing the Bunch--Davies positive-frequency vacuum condition in the subhorizon limit ($\tilde{K}X \gg 1$) fixes the integration constant $A_2 = 0$, leaving
\begin{equation}\label{eq:inf_sol}
\varphi_K(X) = A_1\,X^{\alpha_\varphi}\,H_\nu^{(1)}(\tilde{K}X).
\end{equation}
Under the standard slow-roll proportionality $\mathcal{R}_K \propto \varphi_K$ between the comoving curvature perturbation and the inflaton fluctuation across observable scales, the dimensionless curvature power spectrum scales as $\mathcal{P}_{\mathcal{R}}(K) \propto \mathcal{P}_\varphi(K) \propto K^3|\varphi_K|^2 \propto K^{n_s - 1}$ in the superhorizon limit $\tilde{K}X \ll 1$, giving the scalar spectral index
\begin{equation}\label{eq:ns_def}
n_s - 1 = 3 - 2\nu.
\end{equation}
For a massless inflaton ($m = 0$), we obtain $\nu = \alpha_\varphi = (3 + p_\varphi)/2$, so $|\varphi_K|^2 \propto X^{2(\alpha_\varphi - \nu)} = X^0$ freezes on superhorizon scales and yields a red tilt directly controlled by the geometric friction:
\begin{equation}\label{eq:ns_val}
n_s - 1 = -p_\varphi.
\end{equation}
Matching the Planck measurement $n_s = 0.9649 \pm 0.0042$ \cite{rpp,planck_params,planck_inf} fixes $p_\varphi = 0.0351 \pm 0.0042$ ($\nu \simeq 1.51755$). More generally, for a light quadratic inflaton ($0 < A_t m^2 \ll 1$) governed by the preinflationary potential $V(\varphi)=\frac{1}{2}m^2\varphi^2$ of Eq.~\eqref{lagrange} \cite{p2,anp26}, expanding $\nu$ in Eq.~\eqref{eq:inf_gen} gives $n_s - 1 \simeq -p_\varphi + 2A_t m^2/(3+p_\varphi)$, preserving the red tilt whenever $p_\varphi > 2A_t m^2/(3+p_\varphi)$ and reducing smoothly to Eq.~\eqref{eq:ns_val} for $A_t m^2 \ll p_\varphi$.

\section{Tensor modes $\hat{h}^{TT}_{\alpha\beta}$ and the tensor-to-scalar ratio}\label{sec:tensor}

In Section~\ref{sec:masses} we isolated the linearized scalar trace and inflaton dynamics. We now turn to the transverse-traceless tensor sector $\hat{h}^{TT}_{\alpha\beta}$ to derive its independent wave equation, determine the resulting scale-dependent tensor-to-scalar ratio $\bar{r}(K)$, and evaluate the horizon-crossing bounds using exact Hankel functions.

The dynamics of the transverse-traceless (TT) metric perturbations $\hat{h}^{TT}_{\alpha\beta}$ cannot be determined solely from the trace equation~\eqref{18}; it follows from linearizing the modified Einstein equations~\eqref{ein} on the dressed manifold $\bar{g}_{\alpha\beta}$ together with the geometric flow~\eqref{fff}. Including the Lichnerowicz curvature coupling $2\bar{R}_{\alpha\mu\beta\nu}\hat{h}^{TT\mu\nu}$ required by general covariance, the linearized TT modes obey
\begin{equation}\label{eq:hTT}
\bar{\Box}\hat{h}^{TT}_{\alpha\beta} + 2\bar{R}_{\alpha\mu\beta\nu}\hat{h}^{TT\mu\nu} + \gamma_h\,u^\mu\bar{\nabla}_\mu\hat{h}^{TT}_{\alpha\beta} = \mathcal{J}^{(NL)}_{\alpha\beta},
\end{equation}
where evaluating the background flow coefficients with Eq.~\eqref{884} fixes the tensor geometric friction to
\begin{equation}\label{eq:gamma_h}
\gamma_h(\zeta) \equiv \gamma\,[2 - \bar{\theta}(\zeta)] = \eta(2\zeta+1)[2 - \bar{\theta}(\zeta)],
\end{equation}
and $\mathcal{J}^{(NL)}_{\alpha\beta} = -\gamma\left\{\delta\hat{\sigma}_\mu + [2-h(\zeta)]a\,\delta\hat{A}_\mu\right\}\bar{\nabla}^\mu\hat{h}^{TT}_{\alpha\beta}$ collects the higher-order fluctuation couplings. Because $\eta < 0$ (and hence $\gamma < 0$), requiring positive tensor friction $\gamma_h(\zeta) > 0$ selects $2 - \bar{\theta}(\zeta) < 0$, which restricts $\zeta$ to the physically consistent branch $\zeta > \zeta_c \simeq 5.759$ identified in Table~\ref{tab:signs}.

Introducing the physical dimensionless tensor strain $\tilde{h}_{ij} \equiv X^2 h^{TT}_{ij}$ (proportional to the mixed tensor $h^{TT\,i}{}_j$) and using the future-directed velocity $u^0 = -X/\sqrt{A_t}$, the Lichnerowicz term cancels the curvature-induced $-2$ contribution from $\bar{\Box}h^{TT}_{ij}$, while the covariant time derivative satisfies $u^0\bar{\nabla}_0 h^{TT}_{ij} = -(X/\sqrt{A_t})X^{-2}\tilde{h}_{ij}'$. The linearized mode equation for each polarization therefore reduces to
\begin{equation}\label{eq:ht_mode}
X^2 \tilde{h}_K'' - (p_h + 2) X \tilde{h}_K' + \tilde{K}^2 X^2\,\tilde{h}_K = 0, \qquad p_h \equiv \sqrt{A_t}\,\gamma_h(\zeta) > 0.
\end{equation}
Its general solution is
\begin{equation}\label{eq:ht_gen}
\tilde{h}_K(X) = X^{\alpha_h}\left[A_h\,H_{\nu_h}^{(1)}(\tilde{K}X) + B_h\,H_{\nu_h}^{(2)}(\tilde{K}X)\right], \qquad \alpha_h = \nu_h = \frac{3 + p_h}{2}.
\end{equation}
Selecting the Bunch--Davies positive-frequency vacuum in the subhorizon regime ($\tilde{K}X \gg 1$) sets $B_h = 0$, leaving
\begin{equation}\label{eq:ht_sol}
\tilde{h}_K(X) = A_h\,X^{\alpha_h}\,H_{\nu_h}^{(1)}(\tilde{K}X).
\end{equation}
Because $\alpha_h = \nu_h$, the tensor amplitude freezes on superhorizon scales ($|\tilde{h}_K|^2 \propto X^0$), avoiding tachyonic instabilities. The tensor spectral index is
\begin{equation}\label{eq:nT}
n_T = 3 - 2\nu_h = -p_h < 0,
\end{equation}
which decouples from $n_s$ and breaks the standard single-field slow-roll consistency relation $r = -8 n_T$ \cite{lr99}.

\subsection{Scale-dependent suppression and observational constraint}

With both scalar ($m=0$) and tensor modes freezing on superhorizon scales ($\alpha_\varphi = \nu$ and $\alpha_h = \nu_h$), the $X$-dependence cancels in the superhorizon limit $\tilde{K}X \ll 1$, and the tensor-to-scalar ratio acquires a scale-dependent power law:
\begin{equation}\label{eq:ratio_r}
\bar{r}(K) \propto \frac{|\tilde{h}_K|^2}{|\varphi_K|^2} \propto K^{n_T - (n_s - 1)} = K^{p_\varphi - p_h}.
\end{equation}
Whenever $p_h > p_\varphi \simeq 0.0351$ (realized in the $\zeta > \zeta_c \simeq 5.759$ branch), the tensor spectrum is redder than the scalar spectrum and $\bar{r}(K)$ is suppressed on smaller scales (larger $K$).

\begin{figure*}[!ht]
\centering
\includegraphics[width=0.98\textwidth]{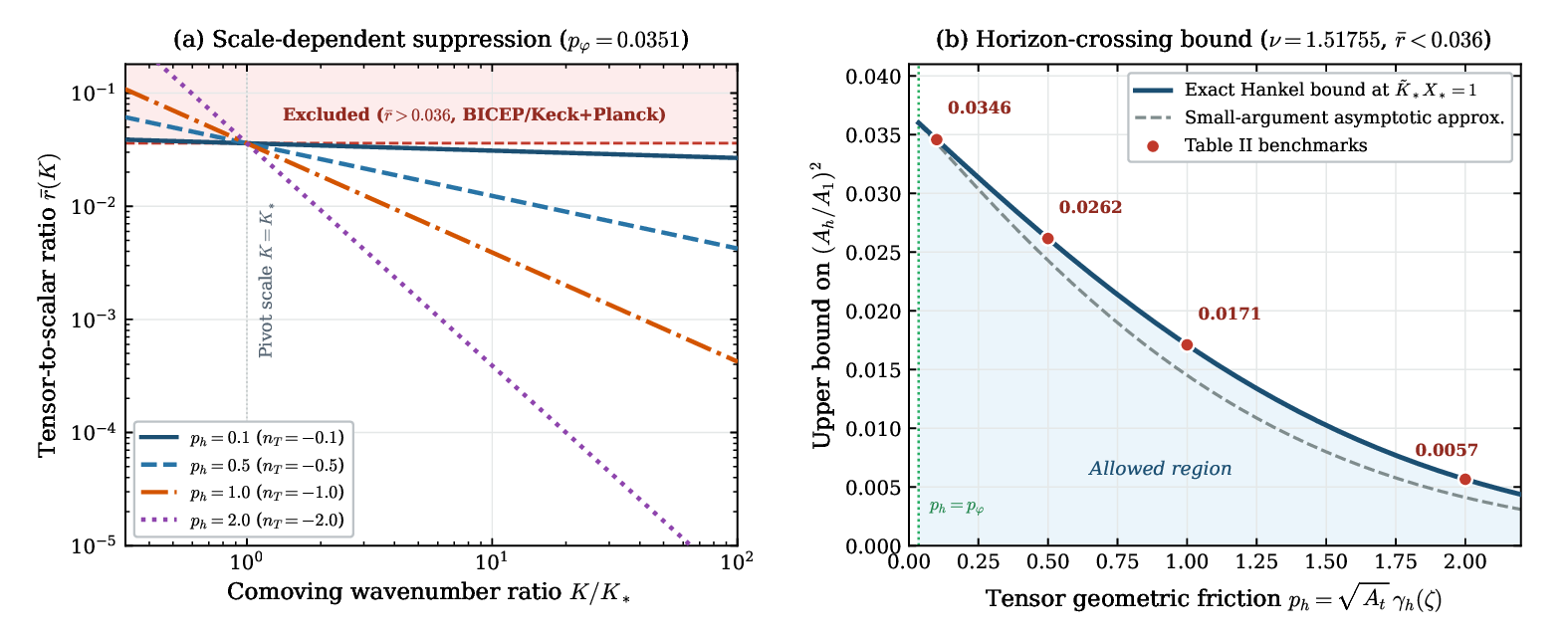}
\caption{(a) Scale-dependent tensor-to-scalar ratio $\bar{r}(K)$ from Eq.~\eqref{eq:ratio_r} for the Planck-matched scalar friction $p_\varphi = 0.0351$ ($n_s = 0.9649$) and representative tensor friction values $p_h \in \{0.1, 0.5, 1.0, 2.0\}$, normalized to the BICEP/Keck+Planck upper limit $\bar{r} = 0.036$ at the pivot scale $K = K_*$. (b) Exact Hankel-function upper bound on $(A_h/A_1)^2$ at horizon crossing ($\tilde{K}_* X_* = 1$) from Eq.~\eqref{eq:Ah} as a function of $p_h$ (solid curve), compared with the small-argument asymptotic approximation (dashed curve) and the four benchmark values from Table~\ref{tab:r_bounds} (markers).}
\label{fig:spectra}
\end{figure*}

Rather than applying a small-argument asymptotic expansion at horizon crossing ($\tilde{K}X = 1$), we evaluate the exact Hankel functions directly at horizon crossing for the pivot scale ($\tilde{K}_* = 1$ in units of $a_0^{-1}$, so $X_* = 1$) and impose the observational bound $\bar{r} < 0.036$ \cite{bicep,bicep16,planck_params}:
\begin{equation}\label{eq:Ah}
\left(\frac{A_h}{A_1}\right)^2 < 0.036\,\frac{\left|H_\nu^{(1)}(1)\right|^2}{\left|H_{\nu_h}^{(1)}(1)\right|^2}.
\end{equation}
Table~\ref{tab:r_bounds} lists the resulting tensor tilt $n_T$ and upper bounds on $(A_h/A_1)^2$ for representative values of $p_h$ with $\nu = 1.51755$. Figure~\ref{fig:spectra} illustrates both the scale-dependent suppression of $\bar{r}(K)$ across comoving wavenumbers and the exact Hankel-function horizon-crossing bound on $(A_h/A_1)^2$ compared against the small-argument asymptotic approximation.

\begin{table}[!ht]
\centering
\setlength{\tabcolsep}{8pt}
\renewcommand{\arraystretch}{1.3}
\begin{tabular}{ccccc}
\hline
$p_h$ & $\nu_h = (3+p_h)/2$ & $n_T = -p_h$ & $|H_{\nu_h}^{(1)}(1)/H_\nu^{(1)}(1)|^2$ & Upper bound on $(A_h/A_1)^2$ \\
\hline
$0.1$ & $1.55$ & $-0.10$ & $1.041$ & $< 0.0346$ \\
$0.5$ & $1.75$ & $-0.50$ & $1.376$ & $< 0.0262$ \\
$1.0$ & $2.00$ & $-1.00$ & $2.105$ & $< 0.0171$ \\
$2.0$ & $2.50$ & $-2.00$ & $6.363$ & $< 0.0057$ \\
\hline
\end{tabular}
\caption{Tensor spectral index $n_T$, exact Hankel ratio at horizon crossing ($\tilde{K}X = 1$), and resulting upper bound on $(A_h/A_1)^2$ from $\bar{r} < 0.036$ for $\nu = 1.51755$.}
\label{tab:r_bounds}
\end{table}

\subsection{Curvature bispectrum and local non-Gaussianity from the $\delta N$ formalism}\label{sec:fnl}

To move beyond a purely dimensional estimate of primordial non-Gaussianity, we compute the superhorizon curvature bispectrum via the second-order $\delta N$ formalism \cite{starob85,lyth,sasaki96,stewartlyth93} for the quadratic preinflationary inflaton potential $V(\varphi) = \frac{1}{2}m^2\varphi^2$ already introduced in Eq.~\eqref{lagrange} and proposed in Refs.~\cite{p2,anp26}. On the dressed background manifold $\bar{g}_{\alpha\beta}$ with proper comoving time $dS = -\sqrt{A_t}\,dX/X$ and constant effective Hubble rate $H_{\rm eff} = 1/\sqrt{A_t}$ sustained by $\lambda_0 > 0$, the homogeneous background inflaton obeys Eq.~\eqref{eq:inf_eom} in the form
\begin{equation}\label{eq:bg_phi}
\ddot{\varphi} + (3 + p_\varphi) H_{\rm eff}\,\dot{\varphi} + m^2\varphi = 0,
\end{equation}
where overdots denote derivatives with respect to $S$ and $p_\varphi = \sqrt{A_t}\,\gamma_\varphi$. In the overdamped slow-roll regime ($A_t m^2 \ll 1$, where $|\ddot{\varphi}| \ll (3 + p_\varphi)H_{\rm eff}|\dot{\varphi}|$), Eq.~\eqref{eq:bg_phi} reduces to $(3 + p_\varphi)H_{\rm eff}\dot{\varphi} \simeq -m^2\varphi$. Integrating the number of $e$-folds from an initial spatially flat hypersurface to the uniform-field preinflationary transition hypersurface $\varphi = \varphi_{\rm end}$ gives
\begin{equation}\label{eq:N_phi}
N(\varphi) = \int_{\varphi_{\rm end}}^{\varphi} \frac{H_{\rm eff}}{-\dot{\varphi}}\,d\varphi'
= \frac{3 + p_\varphi}{A_t m^2}\,\ln\!\left(\frac{\varphi}{\varphi_{\rm end}}\right).
\end{equation}

Expanding the comoving curvature perturbation $\mathcal{R}(\vec{x}) = \delta N$ to second order in the Gaussian horizon-crossing inflaton fluctuation $\delta\varphi(\vec{x})$ yields
\begin{equation}\label{eq:deltaN_exp}
\mathcal{R}(\vec{x}) = N_\varphi\,\delta\varphi(\vec{x}) + \frac{1}{2}\,N_{\varphi\varphi}\,[\delta\varphi(\vec{x})]^2,
\end{equation}
with first and second derivatives
\begin{equation}\label{eq:N_derivs}
N_\varphi = \frac{3 + p_\varphi}{A_t m^2\,\varphi}, \qquad
N_{\varphi\varphi} = -\frac{3 + p_\varphi}{A_t m^2\,\varphi^2}.
\end{equation}
Writing the linear Gaussian perturbation as $\mathcal{R}_g(\vec{x}) \equiv N_\varphi\,\delta\varphi(\vec{x})$, Eq.~\eqref{eq:deltaN_exp} takes the standard local template form $\mathcal{R}(\vec{x}) = \mathcal{R}_g(\vec{x}) + \frac{3}{5}f_{\rm NL}^{\rm local}\,\mathcal{R}_g^2(\vec{x})$, which directly yields the curvature bispectrum in Fourier space:
\begin{equation}\label{eq:bispectrum}
B_{\mathcal{R}}(K_1, K_2, K_3) = \frac{6}{5}\,f_{\rm NL}^{\rm local}\left[P_{\mathcal{R}}(K_1)P_{\mathcal{R}}(K_2) + P_{\mathcal{R}}(K_2)P_{\mathcal{R}}(K_3) + P_{\mathcal{R}}(K_3)P_{\mathcal{R}}(K_1)\right],
\end{equation}
where the local non-Gaussianity parameter is fixed analytically with no free fitting coefficient:
\begin{equation}\label{eq:fnl_exact}
f_{\rm NL}^{\rm local} = \frac{5}{6}\,\frac{N_{\varphi\varphi}}{N_\varphi^2} = -\frac{5}{6}\,\frac{A_t m^2}{3 + p_\varphi}.
\end{equation}

\begin{figure*}[!ht]
\centering
\includegraphics[width=\textwidth]{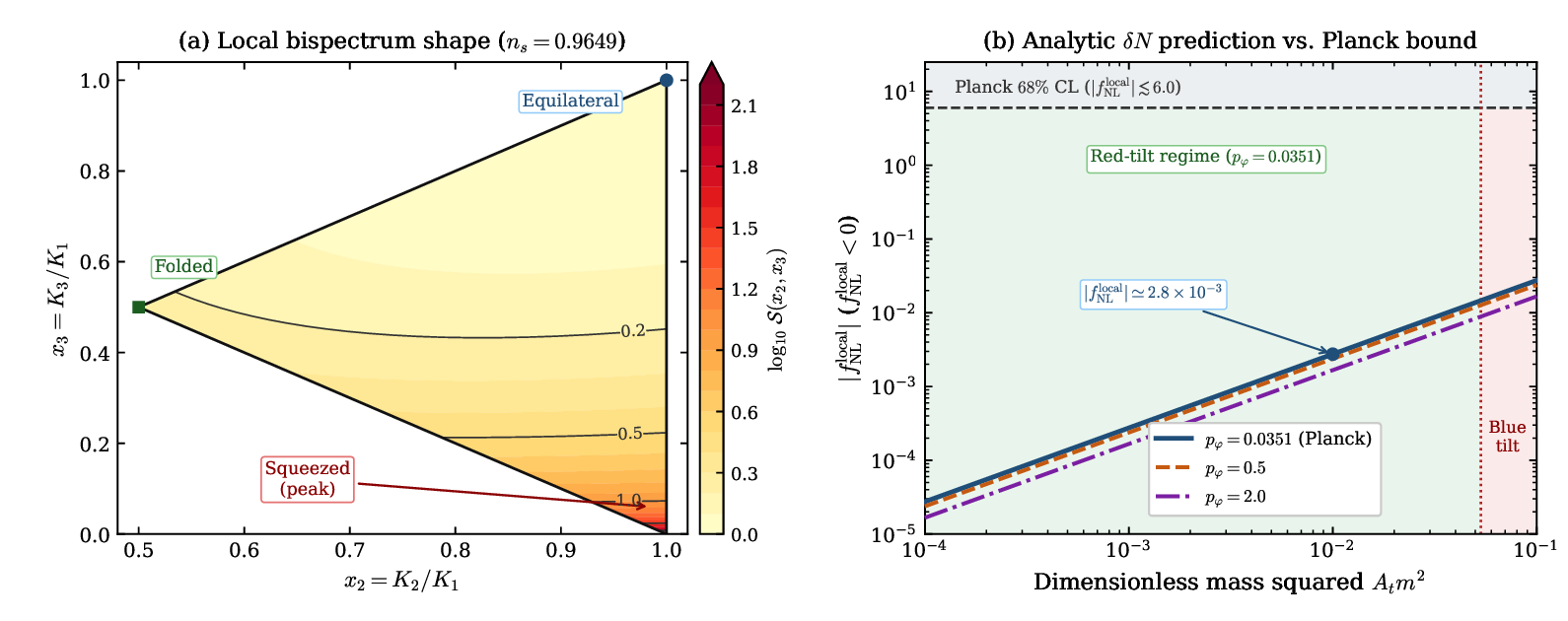}
\caption{(a) Normalized local curvature bispectrum shape function $\mathcal{S}(x_2,x_3) \equiv (K_1 K_2 K_3)^2 B_{\mathcal{R}}(K_1,K_2,K_3)/[K_1^6 B_{\mathcal{R}}(K_1,K_1,K_1)]$ from Eq.~\eqref{eq:bispectrum} for $n_s = 0.9649$ over the triangle domain $1-x_2 \le x_3 \le x_2 \le 1$, exhibiting the characteristic squeezed-limit peak ($x_3 \to 0$, $x_2 \to 1$). (b) Analytic $\delta N$ prediction $|f_{\rm NL}^{\rm local}| = \frac{5}{6}A_t m^2/(3 + p_\varphi)$ ($f_{\rm NL}^{\rm local} < 0$) from Eq.~\eqref{eq:fnl_exact} as a function of $A_t m^2$ for $p_\varphi = 0.0351$ (Planck-matched), $0.5$, and $2.0$, compared against the Planck $68\%$ CL upper bound $|f_{\rm NL}^{\rm local}| \lesssim 6.0$ and the red-tilt boundary $A_t m^2 < (3+p_\varphi)p_\varphi/2 \simeq 0.053$ (vertical dotted line).}
\label{fig:bispectrum}
\end{figure*}

Equation~\eqref{eq:fnl_exact} predicts a strictly negative and naturally suppressed local non-Gaussianity that vanishes smoothly in the massless limit $m \to 0$. For a light quadratic inflaton ($A_t m^2 \lesssim 10^{-2}$) preserving the Planck-matched red tilt ($p_\varphi \simeq 0.0351$), we obtain $|f_{\rm NL}^{\rm local}| \lesssim 2.8 \times 10^{-3}$, fully consistent with the Planck constraint $f_{\rm NL}^{\rm local} = -0.9 \pm 5.1$ at $68\%$ CL \cite{planck_ng}. This $\delta N$ result captures the superhorizon nonlinear evolution on the $\lambda_0$-dominated background (neglecting subdominant intrinsic horizon-crossing three-point correlations, which are likewise slow-roll suppressed, as well as potential equilateral contributions from the derivative couplings in $\mathcal{J}^{(NL)}_{\alpha\beta}$). Figure~\ref{fig:bispectrum} displays the resulting local bispectrum shape in the triangle plane together with the analytic $\delta N$ prediction for $|f_{\rm NL}^{\rm local}|$ against the Planck constraint.

\section{Final remarks and conclusions}\label{sec:conc}

We have developed a self-consistent geometric framework for coupled gravito-electromagnetic fluctuations in preinflationary cosmology based on an extended Palatini manifold with non-metricity and zero torsion. Enforcing Hermiticity ($C_{\mu\nu}^* = C_{\nu\mu}$) on the coincident electromagnetic correlators uniquely sets $A_{12} = 0$, ensuring $\langle\hat{F}_{12}\rangle = 0$ and eliminating any $012$ Bianchi violation, while preserving orthogonal azimuthal electric ($\langle\hat{E}_3\rangle$) and polar magnetic ($\langle\hat{B}^2\rangle$) mean fields sourced by the non-integrable quantum derivative operator $\hat{\partial}_\mu$ within the admissible polar domain $\Theta/a_0 \lesssim 22.2^\circ$ (Fig.~\ref{fig:em_fields}).

At the linearized level, the scalar trace $\delta\hat{\sigma}$ remains massless by shift symmetry and propagates with geometric friction $\gamma_\sigma = \gamma[3 - \bar{\theta}(\zeta)]$, whereas the transverse-traceless tensor modes $\hat{h}^{TT}_{\alpha\beta}$---derived with the Lichnerowicz curvature coupling---propagate with friction $\gamma_h = \gamma[2 - \bar{\theta}(\zeta)]$. Requiring simultaneous positivity of $\lambda_0$, $\langle\hat{\phi}\hat{\phi}\rangle$, $\xi^2$, and the tensor friction $p_h = \sqrt{A_t}\gamma_h$ uniquely selects the branch $\zeta > \zeta_c \simeq 5.759$ with $\eta < 0$ (Table~\ref{tab:signs} and Fig.~\ref{fig:param_branch}). For a future-directed comoving observer ($u^0 = -C X$), a massless (or light quadratic, $A_t m^2 \ll p_\varphi$) inflaton subject to geometric friction $p_\varphi$ naturally produces a red spectral tilt $n_s - 1 \simeq -p_\varphi$, matching Planck ($n_s = 0.9649 \pm 0.0042$) for $p_\varphi \simeq 0.0351$. Both scalar and tensor amplitudes freeze on superhorizon scales ($\alpha_\varphi = \nu$ and $\alpha_h = \nu_h = (3+p_h)/2$), yielding a red tensor tilt $n_T = -p_h$ and a scale-dependent tensor-to-scalar ratio $\bar{r}(K) \propto K^{p_\varphi - p_h}$ that is suppressed on smaller scales whenever $p_h > p_\varphi$. Evaluating the exact Hankel functions at horizon crossing ($\tilde{K}_* X_* = 1$) fixes the normalization bounds $(A_h/A_1)^2$ consistently with $\bar{r} < 0.036$ (Table~\ref{tab:r_bounds} and Fig.~\ref{fig:spectra}). Notably, this decoupling between the scalar and tensor geometric frictions ($p_\varphi$ and $p_h$) breaks the rigid single-field slow-roll relation $r = -8n_T$ that otherwise rules out the quadratic inflaton potential $V(\varphi)=\frac{1}{2}m^2\varphi^2$ on a classical Riemannian background, restoring its observational viability once quantum-geometric metric corrections are included.

Finally, applying the second-order $\delta N$ formalism to the quadratic preinflationary inflaton potential $V(\varphi) = \frac{1}{2}m^2\varphi^2$ \cite{p2,anp26} yields an explicit local curvature bispectrum (Fig.~\ref{fig:bispectrum}) with $f_{\rm NL}^{\rm local} = -\frac{5}{6}A_t m^2/(3 + p_\varphi)$, which is strictly negative, naturally small ($|f_{\rm NL}^{\rm local}| \lesssim 2.8 \times 10^{-3}$ for $A_t m^2 \lesssim 10^{-2}$), and fully compatible with Planck bounds ($f_{\rm NL}^{\rm local} = -0.9 \pm 5.1$ at $68\%$ CL) without any free fitting parameter; the study of second-order induced gravitational waves sourced by $\mathcal{J}^{(NL)}_{\alpha\beta}$ is left for future work.

\begin{acknowledgments}
The authors acknowledge CONICET, Argentina (PIP 11220200100110CO), and UNMdP (80020251100002MP) for financial support.
\end{acknowledgments}

\section*{Data Availability Statement}
No data were created or analyzed in this study.

\end{document}